\documentclass[aps,prl,twocolumn,superscriptaddress,floatfix,10pt]{revtex4-2}
\usepackage{amsmath,amssymb,bm,graphicx,booktabs}
\usepackage{xr-hyper}
\usepackage[colorlinks=true,citecolor=blue,linkcolor=blue,urlcolor=blue]{hyperref}

\makeatletter
\newcommand{\@defsmref}[2]{\@namedef{r@#1}{{#2}{}{}{}{}}}
\IfFileExists{supplement.aux}{%
  \externaldocument[SM-][nocite]{supplement}%
  \@for\@smlbl:=sec:supp_s1,sec:supp_s2,sec:supp_cap,sec:supp_libra,sec:supp_s3,sec:supp_s4,sec:supp_s5,%
                 fig:supp_thresholds,fig:supp_color,%
                 tab:supp_theory,tab:supp_predict,tab:supp_threshold,tab:supp_lambda,%
                 tab:supp_gate_cost,tab:supp_latency,tab:supp_libra_cap,tab:supp_pareto,%
                 tab:supp_willow,tab:supp_willow_calib,tab:supp_willow_ablation,%
                 tab:supp_willow_reimpl,tab:supp_zcz,tab:supp_color\do{%
    \expandafter\let\csname r@\@smlbl\expandafter\endcsname\csname r@SM-\@smlbl\endcsname
  }%
}{%
  \@defsmref{sec:supp_s1}{S1}\@defsmref{sec:supp_s2}{S2}\@defsmref{sec:supp_cap}{S2.1}%
  \@defsmref{sec:supp_libra}{S2.3}\@defsmref{sec:supp_s3}{S3}\@defsmref{sec:supp_s4}{S4}%
  \@defsmref{sec:supp_s5}{S5}\@defsmref{fig:supp_thresholds}{S1}\@defsmref{fig:supp_color}{S2}%
  \@defsmref{tab:supp_theory}{S1}\@defsmref{tab:supp_predict}{S2}\@defsmref{tab:supp_threshold}{S3}%
  \@defsmref{tab:supp_lambda}{S4}\@defsmref{tab:supp_gate_cost}{S5}\@defsmref{tab:supp_latency}{S6}%
  \@defsmref{tab:supp_libra_cap}{S7}\@defsmref{tab:supp_pareto}{S8}\@defsmref{tab:supp_willow}{S9}%
  \@defsmref{tab:supp_willow_calib}{S10}\@defsmref{tab:supp_willow_ablation}{S11}%
  \@defsmref{tab:supp_willow_reimpl}{S12}\@defsmref{tab:supp_zcz}{S13}\@defsmref{tab:supp_color}{S14}%
}
\makeatother

\newcommand{\res}{\ensuremath{\mathrm{res}}}
\newcommand{\capw}{\ensuremath{\tau_{\mathrm{cap}}}}

\begin{document}

\title{Nishimori-Calibrated Decoding Cascades for Topological Quantum Codes}
\author{Tao Chen}%
\affiliation{
Hefei National Laboratory for Physical Sciences at the Microscale and Department of Modern Physics, University of Science and Technology of China, Hefei 230026, China}
\affiliation{Hefei National Laboratory, University of Science and Technology of China, Hefei 230088, China}

\author{Youjin Deng}%
\thanks{yjdeng@ustc.edu.cn}
\affiliation{
Hefei National Laboratory for Physical Sciences at the Microscale and Department of Modern Physics, University of Science and Technology of China, Hefei 230026, China}
\affiliation{Hefei National Laboratory, University of Science and Technology of China, Hefei 230088, China}

\author{Fusheng Chen}
\thanks{cfskaka@ustc.edu.cn}
\affiliation{
Hefei National Laboratory for Physical Sciences at the Microscale and Department of Modern Physics, University of Science and Technology of China, Hefei 230026, China}
\affiliation{Hefei National Laboratory, University of Science and Technology of China, Hefei 230088, China}
\affiliation{Shanghai Research Center for Quantum Science and CAS Center for Excellence in Quantum Information and Quantum Physics, University of Science and Technology of China, Shanghai 201315, China} 

\date{\today}

\begin{abstract}
Fast graph-matching decoders for topological quantum codes achieve high throughput but trail slower hypergraph solvers in accuracy. Confidence-gated cascades bridge this divide by deferring only uncertain syndromes, yet existing gates rely on empirical threshold tuning. Here we calibrate the complementary matching gap $g$ on surface and color codes so that its failure probability follows the Nishimori logistic law $\Pr(\mathrm{fail}\mid g)\simeq(1+e^{ag})^{-1}$ ($a\simeq 1$). Combined with large-deviation scaling near the decision boundary, this symmetry sets the gate threshold from a chosen risk tolerance and proves that whenever the slow decoder's error-suppression factor $\Lambda_s$ stays below the square of the fast decoder's ($\Lambda_s<\Lambda_c^2$), deferral vanishes exponentially with distance---delivering hypergraph accuracy at matching-scale asymptotic cost. Paired with an exact boundary cap, these cascades reproduce hypergraph thresholds and closely track near-optimal accuracy across surface codes, color codes, Willow, and Zuchongzhi 3.2 data while cutting hypergraph decoding time by one to two orders of magnitude below threshold.
\end{abstract}

\maketitle

\emph{Introduction.---}%
Fault-tolerant quantum computation requires classical decoders that keep up with microsecond stabilizer cycles while preserving exponential logical error suppression~\cite{fowler2012,google2023,google2025,he2025zuchongzhi}. Fast graph decoders---including minimum-weight perfect matching (MWPM)~\cite{edmonds1965,pymatching2022,sparse2023,fowler2013corr}, union-find~\cite{delfosse2021}, and M\"obius restriction-lattice matchers~\cite{sahay2022mobius,gidney2023color}---achieve high throughput by decomposing multi-detector circuit faults, such as $Y$ errors in surface codes or three-body face faults in color codes, into pairwise edges. Neglecting these hyperedge correlations, however, inflates logical error rates by up to twofold on surface codes and by more than an order of magnitude on color codes~\cite{gidney2023color,jones2024,beni2025}. Near-optimal hypergraph decoders, including tensor networks~\cite{bsv2014}, belief-matching and ordered-statistics decoders~\cite{higgott2023,roffe2020}, heuristic search (Tesseract)~\cite{beni2025}, and perturbed-prior ensembles (Harmony and Libra)~\cite{shutty2024,jones2024}, recover this accuracy at orders-of-magnitude higher runtime.

Because subthreshold logical failures concentrate in a rare fraction of ambiguous syndromes~\cite{wang2003,chen2025}, selective decoder switching can resolve typical shots locally and reserve hypergraph decoding for low-confidence records. Recent studies have formalized confidence-based decoder switching under explicit logical-error-overhead constraints using complementary (MWPM) and cluster (union-find) gaps~\cite{bombin2024,yoked2023,meister2024,toshio2025switching}, gated matching-synthesis ensembles~\cite{jones2024}, early-stopping soft-output bounds~\cite{kishi2026extracluster,shirgure2026fastgap}, and gap-based postselection and lattice surgery~\cite{bombin2024,cultivation2024,akahoshi2025}. Yet existing cascades still set switching cutoffs empirically---as a fixed threshold ($20\,\mathrm{dB}$ in Libra~\cite{jones2024}) or via gap histograms simulated at each distance~\cite{toshio2025switching}---without closed-form scaling laws, and uncapped complementary solves incur growing $O(d^3)$ search overhead even on unambiguous shots.

\begin{figure}[tb]
\includegraphics[width=\columnwidth]{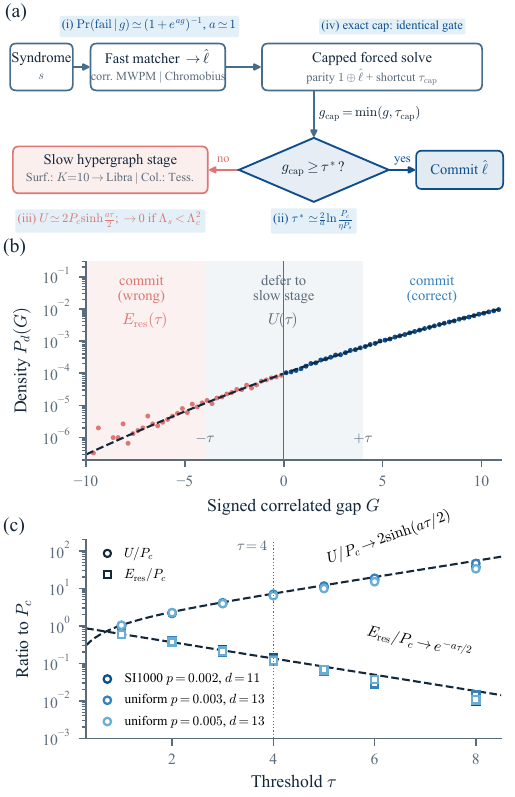}
\caption{Calibrated gap-gated decoding. (a)~Framework: a forced opposite-parity solve gives the gap of $\hat\ell$ (capped via a boundary shortcut on the surface code); shots with $g_{\mathrm{cap}}\geq\tau^*$ commit, while the rest defer to a hypergraph solver ($K=10\to\mathrm{Libra}$ on surface codes; Tesseract on color codes). Labels (i)--(iv) mark Eqs.~\eqref{eq:calib}, \eqref{eq:tau_opt}, \eqref{eq:universal}--\eqref{eq:free}, and~\eqref{eq:cap}. (b)~Signed correlated gap density $P_d(G)$ ($G=+g$ if correct, $-g$ if wrong) at $d=9$, uniform $p=0.003$ ($1.2\times 10^7$ shots), with quadratic fit Eq.~\eqref{eq:quad} (dashed). (c)~Deferred fraction $U(\tau)$ and committed residual error $E_\res(\tau)$, normalized by $P_c=\Pr(G<0)$, at held-out $d=11,13$; dashed curves show Eq.~\eqref{eq:universal} at $a=1$.}
\label{fig:idea}
\end{figure}

Here we establish an analytical design framework grounded in Nishimori calibration~\cite{nishimori1981,dennis2002} and large-deviation scaling~\cite{chen2025,touchette2009} [Fig.~\ref{fig:idea}(a)]. We first show how shared-graph correlated matching on surface codes and normalized restriction-lattice margins on color codes achieve approximate unit-slope calibration ($a\simeq 1$). From this symmetry, we replace empirical cutoffs with a closed-form threshold $\tau^*(\eta)$ set by the allowed fractional error overhead $\eta$, predict larger-distance deferral workloads from small-$d$ fits, and derive the sufficient asymptotic condition $\Lambda_s<\Lambda_c^2$ for vanishing slow-stage overhead. Because the gate only tests $g\geq\tau^*$, a single boundary shortcut edge caps the complementary solve at $g_{\mathrm{cap}}=\min(g,\capw)$ without changing any decision, cutting large-$d$ gate overhead fivefold. Across rotated surface codes, triangular $6.6.6$ color codes with superdense circuits, and $4.1\times 10^7$ experimental shots from Willow~\cite{google2025} and Zuchongzhi 3.2~\cite{he2025zuchongzhi}, these training-free cascades reproduce hypergraph thresholds and closely track hypergraph error suppression at a small fraction of hypergraph decoding cost.

\emph{Nishimori calibration and cascade scaling laws.---}%
For a stabilizer code with one binary logical observable, syndrome-compatible circuit faults partition into two logical classes $\ell\in\{0,1\}$ with probabilities $Z_\ell(s)=\sum_{E\in\mathcal{L}_\ell(s)}\Pr(E)$. Under the Nishimori (matched-model) condition~\cite{nishimori1981,dennis2002,wang2003}, the exact maximum-likelihood decision $\hat\ell_{\mathrm{ML}}$ has free-energy difference $F(s)=\ln[Z_{\hat\ell_{\mathrm{ML}}}(s)/Z_{1\oplus\hat\ell_{\mathrm{ML}}}(s)]$ and exact failure probability $\Pr(\mathrm{fail}\mid F)=(1+e^{F(s)})^{-1}$.

Fast graph matchers approximate $-\ln Z_\ell$ by minimum-weight cost $w_\ell$ (in natural-log likelihood units), returning prediction $\hat\ell$ and complementary gap $g=w_{1\oplus\hat\ell}-w_{\hat\ell}$~\cite{bombin2024,yoked2023,meister2024}. Writing $Z_\ell=e^{-w_\ell}A_\ell$ gives $F(s)=g+\ln(A_{\hat\ell}/A_{1\oplus\hat\ell})$ when $\hat\ell=\hat\ell_{\mathrm{ML}}$, where $A_\ell$ is path multiplicity. Following Refs.~\cite{yoked2023,toshio2025switching}, we quantify calibration via the logistic slope $a$ in
\begin{equation}
\Pr(\mathrm{fail}\mid g)\simeq\frac{1}{1+e^{ag}}.
\label{eq:calib}
\end{equation}
Unlike the exact Nishimori identity for $F(s)$, calibration of the ground-state gap $g$ is empirical and shifted by the entropic offset $\ln(A_{\hat\ell}/A_{1\oplus\hat\ell})$. Unit slope ($a\simeq 1$) indicates that $g$ is approximately calibrated as a conditional failure predictor, enabling threshold estimation given $P_c/P_s$ and a chosen risk tolerance, as well as online risk monitoring. Smaller $a<1$ signals unsafe overconfidence (as in $a\approx 0.9$ in Ref.~\cite{yoked2023}), whereas $a>1$ is conservative (underconfident).

Achieving $a\simeq 1$ requires evaluating both classes on the same graph relative to the unmodified prediction $\hat\ell$. On the surface code, uncorrelated MWPM ignores correlated $Y$ faults ($a_{\mathrm{uncorr}}=0.81$--$0.90$). In two-pass correlated MWPM, forcing opposite parities before Pass~1 alters the initial matching and compares the two classes on incompatible Pass-2 graphs, inflating errors by $40$--$50\%$ at $d=5$--$9$. Instead, we apply weight updates from one unforced Pass-1 matching $M_1$ to both the nominal Pass-2 graph $\mathcal{G}$ and its observable-augmented counterpart $\mathcal{G}_{\mathrm{aug}}$---extending Ref.~\cite{yoked2023} to two-pass matching. This shared-graph gap matches PyMatching's correlated prediction on $>99.995\%$ of shots and lifts the global slope to $a=0.94$--$1.03$ at $d\leq 9$ (mildly overconfident at $a\approx 0.94$--$0.96$ under SI1000 $p=0.002$; Supplemental Material (SM)~\cite{supplemental}, \hyperref[sec:supp_s1]{Sec.~S1}, Table~\ref{tab:supp_theory}). At $d=11,13$ under uniform $p=0.003$, tail curvature lifts global $a$ to $1.08$--$1.15$, while the local boundary slope stays $a_{\mathrm{loc}}=1.00$--$1.01$.

The same principle extends to the triangular $6.6.6$ color code~\cite{sahay2022mobius,gidney2023color}. Appending the observable as an auxiliary boundary-colored detector turns observable-flipping boundary faults into valid three-color triplets. Because Chromobius embeds $1$-, $2$-, and $3$-detector faults redundantly across restricted M\"obius subgraphs (median matching-to-fault weight ratios $1.7$--$1.9$), we keep unmodified Chromobius's prediction $\hat\ell$ and apply a factor-$1/2$ normalization:
\begin{equation}
g=\frac{w_{1\oplus\hat\ell}-w_{\hat\ell}}{2}.
\label{eq:color_gap}
\end{equation}
On the superdense $r=4d$ circuits benchmarked below, this score tracks $(1+e^g)^{-1}$ over four decades ($d=7, p=0.1\%$) and lifts the slope at $p=0.1\%$ ($d=5$--$13$) from $a_{\mathrm{raw}}\approx 0.53$--$0.60$ to $a\approx 1.07$--$1.21$ (up to $1.31$ at $p=0.05\%$), with rare $g<0$ disagreements ($0.04$--$2.3\%$) always deferred; by contrast, on Stim's $d=5, p=0.2\%$ circuit, forced Tesseract tracks $(1+e^g)^{-1}$ whereas forced BP-OSD-0 stalls at $\Pr(\mathrm{fail}\mid g)\approx 0.2$ due to loopy-BP overconfidence [SM, Fig.~\ref{fig:supp_color}(a), \hyperref[sec:supp_s5]{Sec.~S5}; cf.~\cite{wills2026forced}].

Signing the gap by outcome ($G=\pm g$ for success/failure, so $P_c=\Pr(G<0)$ [Fig.~\ref{fig:idea}(b)]) links gap statistics to cascade cost. A threshold $\tau$ defers $U(\tau)=\Pr(|G|<\tau)$ and leaves committed error $E_\res(\tau)=\Pr(G\leq-\tau)$, estimable online from uncapped gaps via $\widehat{E}_\res(\tau)=N^{-1}\sum_{g_i\geq\tau}(1+e^{ag_i})^{-1}$ [SM, Fig.~\ref{fig:supp_color}(b); the capped gap $g_{\mathrm{cap}}$ below is used strictly for gate decisions, since substituting $\capw$ into the decreasing logistic model overestimates the model risk of capped shots]. Equation~\eqref{eq:calib} enforces detailed balance $P_d(-G)=P_d(G)e^{-aG}$, the consistency symmetry of classical LDPC density evolution~\cite{richardson2008}. Combining this with large-deviation scaling $P_d(G)\asymp e^{-dI(G/d)}$ ($\lim_{d\to\infty}d^{-1}\ln P_d(xd)=-I(x)$)~\cite{chen2025,touchette2009} and expanding $I_{\mathrm{even}}(G/d)$ around $G=0$ gives
\begin{equation}
\ln P_d(G)\simeq c_0+\frac{a_{\mathrm{loc}} G}{2}-\frac{G^2}{2\sigma_d^2},\qquad \sigma_d^2=\kappa(p)\,d+b(p),
\label{eq:quad}
\end{equation}
with local slope $a_{\mathrm{loc}}=2c_1\in[0.93,1.02]$ across $d=7$--$13$ (SM, Table~\ref{tab:supp_theory}). At fixed $\tau$, $\sigma_d^2\propto d$ flattens curvature over $|G|\lesssim\tau$, giving the fixed-threshold limits (writing $a$ for $a_{\mathrm{loc}}$)
\begin{equation}
\frac{U(\tau)}{P_c}\longrightarrow 2\sinh\frac{a\tau}{2},\qquad \frac{E_\res(\tau)}{P_c}\longrightarrow e^{-a\tau/2},
\label{eq:universal}
\end{equation}
with finite-$d$ Gaussian corrections in SM \hyperref[sec:supp_s1]{Sec.~S1}. Fixing $a=1$ and fitting $\sigma_d^2=\kappa d+b$ at $d\leq 9$ predicts held-out $U(\tau)/P_c$ ($d=11,13$) within $15\%$ for $\tau=4,8$, while systematically underestimating $E_\res(4)/P_c$ (by $27\%$ at held-out $d=11$ and $2.2\times$ at $d=5$ under SI1000) due to mild overconfidence ($a\approx 0.95$) and left-tail skewness [Fig.~\ref{fig:idea}(c); SM, Table~\ref{tab:supp_predict}]; at $\tau=4$, the fixed-threshold limit gives $e^{-\tau/2}=0.135$, compared with measured ratios of $0.094$--$0.156$.

These relations set a sufficient-risk gate threshold. Pairing a fast gate ($P_c\asymp\Lambda_c^{-(d+1)/2}$) with a slow solver ($P_s\asymp\Lambda_s^{-(d+1)/2}$) obeys $P_{\mathrm{casc}}\leq E_\res(\tau)+P_s$. Requiring $E_\res(\tau)\leq\eta P_s$ for tolerance $\eta>0$ while minimizing $\mathbb{E}[T]=T_f+U(\tau)T_s$ sets $E_\res(\tau^*)=\eta P_s$ (the risk-constrained counterpart to Chow's reject rule~\cite{chow1970}; SM, \hyperref[sec:supp_s1]{Sec.~S1}). In the fixed-$\tau$ large-variance limit where curvature is negligible ($\sigma_d^2\gg(\tau^*)^2$; finite-$d$ Gaussian form in SM, \hyperref[sec:supp_s1]{Sec.~S1}), Eq.~\eqref{eq:universal} yields
\begin{equation}
\tau^*(\eta)\simeq\frac{2}{a}\ln\!\left(\frac{P_c}{\eta P_s}\right),\qquad
U(\tau^*)\simeq P_c\left(\frac{P_c}{\eta P_s}-\frac{\eta P_s}{P_c}\right).
\label{eq:tau_opt}
\end{equation}
Given $P_c/P_s$, Eq.~\eqref{eq:tau_opt} trades an opaque cutoff for a transferable risk budget $\eta$, explaining the threshold scale across both codes: $\tau=4$ on the surface code ($P_c/P_s\approx 1.5$--$2$, $\eta\approx 0.25$, near Libra's $20\,\mathrm{dB}=\ln 100\approx 4.61$~\cite{jones2024}) and $\tau=8$ on the color code ($P_c/P_s\approx 15$--$70$ at $d=7$--$9$, where finite-$d$ Gaussian curvature further tightens $E_\res$; SM, \hyperref[sec:supp_s1]{Sec.~S1}).

As $d\to\infty$, keeping $E_\res(\tau_d)\leq\eta P_s$ requires $\tau_d\propto d$, where $\tau_d^2/\sigma_d^2\propto d$ invalidates Eq.~\eqref{eq:tau_opt} and the full rate function $I(G/d)$ governs scaling. By convexity of $I$ and detailed balance, $\tau_d\propto d$ preserves $\Lambda_s$ while making $U(\tau_d)$ decay exponentially whenever
\begin{equation}
\Lambda_c<\Lambda_s<\Lambda_c^2,
\label{eq:free}
\end{equation}
the cascade analogue of Forney's erasure-exponent trade-off~\cite{forney1968} and the postselection bound $b\geq 2$ of Ref.~\cite{chen2025} (SM, \hyperref[sec:supp_s1]{Sec.~S1}). Physically, detailed balance ties the two sides of $G=0$ one-to-one: raising $\tau$ suppresses left-tail committed errors by at least the exponential rate that it increases right-tail deferrals. Every slow-decoder suppression factor strictly below $\Lambda_c^2$ can therefore be retained while the deferred fraction decays exponentially, with rate-function curvature only widening this feasible range (up to $\Lambda_c^4$ for a quadratic $I$; SM, \hyperref[sec:supp_s1]{Sec.~S1}). Equation~\eqref{eq:free} is thus a shape-independent sufficient condition below $p_{\mathrm{th},c}$ (where $r_c>0$). Whenever Eq.~\eqref{eq:free} holds---or $I(t)>\gamma, I(-t)>r_s$ for a slow solver with conditional runtime $\asymp e^{\gamma d}$---slow-stage overhead vanishes asymptotically, leaving only the fast gate. Under fixed $\tau$, $E_\res(\tau)/P_c\to e^{-a\tau/2}$ stays constant, preserving $\Lambda_s$ up to the finite-size crossover $(\Lambda_s/\Lambda_c)^{(d+1)/2}\sim e^{a\tau/2}$ ($d\approx 40$ at $\tau=4$).

\begin{figure*}[tb]
    \includegraphics[width=\textwidth]{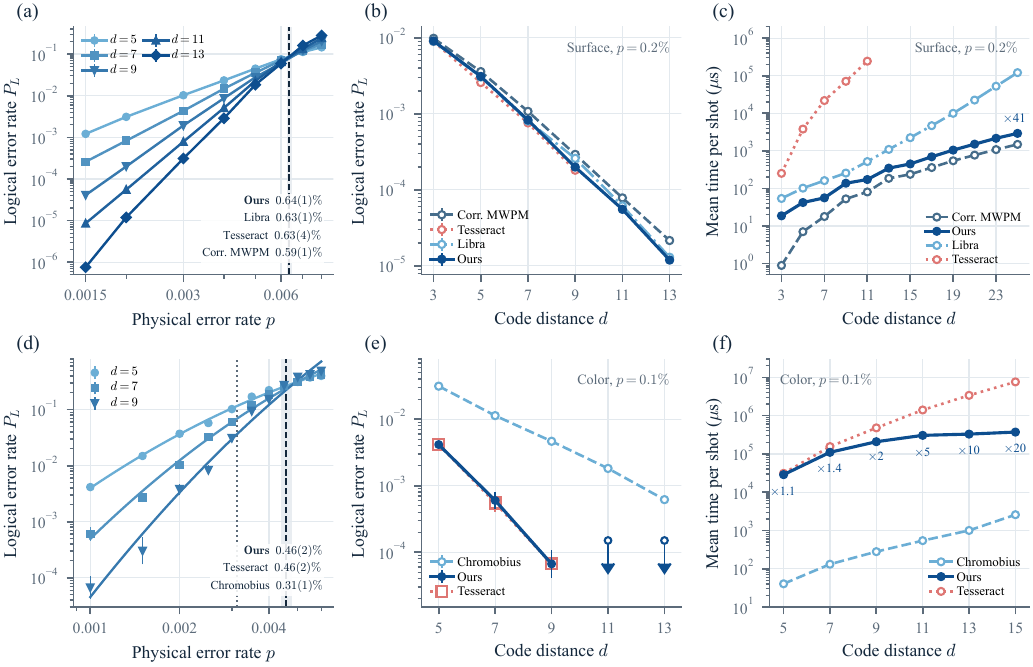}
    \caption{Circuit-level benchmarks across surface and color codes. (a)--(c)~Rotated surface code (SI1000): (a)~$P_L$ for $d=5$--$13$; dashed line and band mark the cascade threshold $0.64(1)\%$ ($95\%$ intervals in panels~(a),(d)), matching Libra and Tesseract (SM, Fig.~\ref{fig:supp_thresholds}). (b)~$P_L$ vs $d$ at $p=0.2\%$. (c)~Mean single-core time per shot at $p=0.2\%$ ($d=3$--$25$); $\times 41$ marks the speedup over our uncapped Libra baseline at $d=25$ ($2.92$ vs $121\,\mathrm{ms}$; SM, Tables~\ref{tab:supp_threshold}--\ref{tab:supp_libra_cap}). (d)--(f)~Triangular $6.6.6$ color code with superdense circuits~\cite{gidney2023color} ($r=4d$, $\tau=8$): (d)~Threshold crossing ($d=5$--$9$). (e)~$P_L$ at $p=0.1\%$ ($68\%$ Jeffreys intervals); arrows at $d=11,13$ show $95\%$ upper bounds ($1.5\times 10^{-4}$) from zero failures in $2\times 10^4$ shots. (f)~Mean single-core time per shot at $p=0.1\%$ with speedups over identical standalone degree-3 error-sparsified Tesseract ($\times 1.1$ to $\times 20$; $d=11$--$15$ Tesseract times from random subsamples; SM, Table~\ref{tab:supp_color}; $p=0.05\%$ in Fig.~\ref{fig:supp_color}(c)).}
    \label{fig:bench}
\end{figure*}

\emph{Exact boundary cap and hierarchical cascade.---}%
Because our threshold law reduces gating to testing $g\geq\tau^*(\eta)$, computing large gaps wastes work: forcing parity $1\oplus\hat\ell$ places a defect on observable node $v_{\mathrm{obs}}$, expanding the Sparse Blossom search across the $O(d^3)$ spacetime graph even on easy shots. Adding a single shortcut edge of weight $\capw>\tau$ from $v_{\mathrm{obs}}$ to the boundary yields minimum forced weight $\min(w_{1\oplus\hat\ell},w_{\hat\ell}+\capw)$, giving the exact capped gap
\begin{equation}
g_{\mathrm{cap}}=\min(g,\capw).
\label{eq:cap}
\end{equation}
Unlike early-stopping matcher modifications or approximate soft-output bounds~\cite{kishi2026extracluster,shirgure2026fastgap}, this single-edge graph edit requires no algorithmic changes and preserves every accept-or-defer decision identically. Setting $\tau=4,\capw=5$ cuts gate cost at $d=15$ from $9.3\times$ to $1.9\times$ correlated MWPM (SI1000 $p=0.2\%$; SM, Table~\ref{tab:supp_gate_cost}); growing $\tau_d\propto d$ asymptotically would require scaling $\capw>\tau_d$ in tandem, gradually reducing this gain. On color codes, Chromobius is already orders of magnitude faster than Tesseract, so no cap is needed.

Because this threshold-guided shortcut modifies only the graph, it is also portable to any gap-gated matcher: inserting it into our C++ Libra baseline leaves all predictions and deferrals identical across $3.05\times 10^6$ records while speeding up large-$d$, low-deferral decoding up to $35\times$ at $d=25$ (SM, Table~\ref{tab:supp_libra_cap}).

To keep latency low in high-deferral regimes---where boundary capping alone saves only $1.0$--$1.25\times$ (SM, Table~\ref{tab:supp_libra_cap})---deferred surface-code records ($g<4$) enter a compact $K=10$ matching-synthesis stage reusing $M_1$. Each candidate is rescored by the best compatible DEM cover found by branch-and-bound (avoiding edge double-counting), and class Boltzmann weights are summed; only records with close lowest class costs (empirical cutoff $|C_1-C_0|<2$; $0\%$ observed at $d\geq 13$, SI1000 $p=0.2\%$) escalate to the 60-member Libra ensemble (three-stage bound in SM, \hyperref[sec:supp_s2]{Sec.~S2}). Color-code records with $g<8$ escalate directly to degree-3 error-sparsified Tesseract (SM, \hyperref[sec:supp_s5]{Sec.~S5}).

\emph{Cross-code and hardware benchmarks.---}%
With theory-guided thresholds ($\tau=4$ surface, $\tau=8$ color), our cascades reproduce hypergraph thresholds and closely track hypergraph accuracy in offline single-core C++ proof-of-principle benchmarks (Fig.~\ref{fig:bench}). On rotated surface codes under Stim~\cite{stim2021} SI1000~\cite{gidney2021honeycomb} and uniform noise [Fig.~\ref{fig:bench}(a)--(c); SM, Tables~\ref{tab:supp_threshold}--\ref{tab:supp_pareto}], the cascade achieves thresholds of $0.64\%$ (SI1000) and $0.93\%$ (uniform), matching Libra ($0.63\%$/$0.93\%$) and Tesseract ($0.63\%$/$0.94\%$) while exceeding correlated MWPM ($0.59\%$/$0.88\%$; threshold agreement follows from high deferral near threshold). Below threshold ($d=7$--$13$), its $P_L$ stays close to our Libra baseline (from $2\%$ below to $9\%$ above Libra at $d=13$ on full-statistics points, and from $16\%$ below to $9\%$ above across all full-statistics $d=7$--$13$ rows; SM, Table~\ref{tab:supp_pareto}) at $2.1$--$4.4\times$ lower latency. At $d=11$ it runs $\sim 1400$--$2600\times$ faster than Tesseract (within $1.2$--$3.2\%$ of exact maximum-likelihood decoding at $d=3$). At $d=25$, combining our threshold-guided boundary cap with our lighter shared-graph gate achieves $41\times$ (SI1000) and $25.5\times$ (uniform) speedups over uncapped C++ Libra in pinned-core timings---putting gate cost at $\approx 2\times$ correlated MWPM---while inserting our boundary cap alone into Libra in paired same-process benchmarks yields $34.7\times$ ($21.7\times$ uniform) at $d=25$ with identical decisions across $3.05\times 10^6$ records, but only $1.0$--$1.25\times$ in high-deferral regimes ($d\leq 13$, SI1000 $p=0.004$, and Willow), where our $K=10\to 60$ hierarchy independently delivers $1.8$--$2.4\times$ lower latency over uncapped Libra (SM, Tables~\ref{tab:supp_latency}--\ref{tab:supp_pareto}, \ref{tab:supp_willow_ablation}).

On triangular $6.6.6$ color codes with superdense circuits ($r=4d$)~\cite{gidney2023color}, where no cap is used and all savings come purely from calibrated gating, the $\tau=8$ cascade lifts the threshold from Chromobius's $0.31\%$ to Tesseract's $0.46\%$ [Fig.~\ref{fig:bench}(d)]. At $p=0.1\%$, it closely matches standalone degree-3 error-sparsified Tesseract across $d=5$--$9$ ($83$ vs $83$, $12$ vs $11$, and $4$ vs $4$ failures at $d=5,7,9$), cutting $d=9$ errors $69\times$ below Chromobius ($95\%$ CI $27$--$250\times$), and records zero failures in $2\times 10^4$ shots at $d=11$--$15$ ($95\%$ upper bound $1.5\times 10^{-4}$), though finite-size scaling suggests that fixed $\tau=8$ nears its crossover around $d\gtrsim 9$--$11$, where larger distances may require raising the threshold with $d$ [Fig.~\ref{fig:bench}(e); SM, Table~\ref{tab:supp_color}]. Deferral falls to $2.3\%$ at $d=15$, raising speedups over standalone Tesseract from $1.1\times$ ($d=5$) to $4.6\times$ ($d=11$), $10.3\times$ ($d=13$), and $20.5\times$ ($d=15$) [Fig.~\ref{fig:bench}(f)]; at $p=0.05\%$, deferral drops to $0.13\%$ ($d=13$), yielding $6$--$17\times$ ($d=7$--$9$) and $55$--$96\times$ ($d=11$--$13$) speedups [SM, Fig.~\ref{fig:supp_color}(c), Table~\ref{tab:supp_color}]. This training-free, CPU-only cascade complements concatenated MWPM~\cite{lee2025concatenated} and neural color-code decoders~\cite{alphaqubit2,lavasani2026helios} with an explicit per-shot risk estimate.

\begin{figure}[tbp]
\includegraphics[width=\columnwidth]{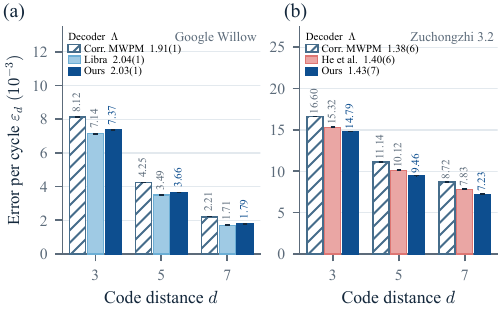}
\caption{Experimental syndrome decoding: logical error per cycle $\varepsilon_d$ ($10^{-3}$, printed above bars) with $95\%$ intervals (smaller than bar caps where invisible). (a)~Google Willow (RL-optimized prior, $2.1\times 10^7$ shots)~\cite{google2025,sivak2024}: PyMatching correlated MWPM (hatched), Google's published Libra, and our cascade. (b)~USTC Zuchongzhi 3.2 ($1.96\times 10^7$ shots): correlated MWPM (hatched), belief-matching of Ref.~\cite{he2025zuchongzhi} ($1\sigma$ scaled to $95\%$), and our cascade. Legends give $\Lambda$ from $\varepsilon_d\propto\Lambda^{-(d+1)/2}$ (SM, \hyperref[sec:supp_s4]{Sec.~S4}).}
\label{fig:hw}
\end{figure}

We next apply the unchanged surface-code cascade to $4.1\times 10^7$ experimental memory shots (Fig.~\ref{fig:hw}; SM, \hyperref[sec:supp_s4]{Sec.~S4}). On Google's 105-qubit Willow processor ($2.1\times 10^7$ shots, RL prior~\cite{google2025,sivak2024}), it reduces $\varepsilon_7$ by $19\%$ relative to PyMatching correlated MWPM ($0.179(1)\%$ vs $0.221(1)\%$) and $15\%$ relative to Google's correlated matcher. It achieves a comparable suppression factor to Google's published Libra ($\Lambda=2.03(1)$ vs $2.04(1)$), with $\varepsilon_7$ within $5\%$ of Libra's $0.171(1)\%$ (SM, Table~\ref{tab:supp_willow}; neural decoding reached $\Lambda=2.14$ in Ref.~\cite{google2025}). Against our timed C++ Libra baseline on identical shots (within $1$--$4\%$ of Google's failure counts; SM, Table~\ref{tab:supp_willow_reimpl}), the cascade matches accuracy on five of six $t=10,30$ runs (trailing slightly at $d=7, t=10$) at $1.8$--$2.2\times$ lower mean latency, because the $K=10$ tier resolves most deferrals in this near-threshold ($\Lambda\approx 2$) regime where capping alone saves $\leq 10\%$ inside Libra (SM, Tables~\ref{tab:supp_willow_ablation}, \ref{tab:supp_libra_cap}). On USTC's Zuchongzhi 3.2 processor ($1.96\times 10^7$ shots)~\cite{he2025zuchongzhi}, it reduces $\varepsilon_7$ by $17\%$ relative to correlated MWPM ($0.723(2)\%$ vs $0.872(3)\%$; $0.717(3)\%$ vs $0.845(3)\%$ on the calibrated DEM of Ref.~\cite{zhang2026parallel}) and $7.7\%$ relative to published belief-matching, with comparable $\Lambda$ ($1.43(7)$ vs $1.40(6)$; SM, Table~\ref{tab:supp_zcz}).

\emph{Outlook.---}%
Combining Nishimori gap calibration, large-deviation threshold laws, and threshold-guided boundary capping turns fast graph matchers into predictable gates for hypergraph decoding. Although our single-core C++ benchmarks run offline on full-memory records, when $U(\tau^*)<1\%$ (e.g., SI1000 $p=0.2\%, d\geq 7$) the $99$th-percentile latency also collapses to fast-gate timescales (SM, Table~\ref{tab:supp_latency}); in parallel sliding-window decoders~\cite{toshio2025switching}, rare slow escalations are naturally suited to an asynchronous worker pool, whose sizing and tail-queue behavior remain to be tested under realistic arrival rates. Because longitudinal path multiplicity and multi-slice failure accumulation degrade global calibration in unwindowed deep circuits ($t\gg d$; SM, Table~\ref{tab:supp_willow_calib}), embedding our capped gate into $O(d)$ double-window streaming decoders~\cite{toshio2025switching} alongside online DEM estimation~\cite{sivak2024,blumekohout2025dem,takou2025dem,arms2025willowdem,bhardwaj2026drift} is the natural path to continuous operation. On color-code hardware, large runtime savings will emerge once physical noise falls well below $0.46\%$~\cite{google2025color}. Extending calibrated fast scores to general quantum LDPC codes~\cite{wills2026forced} remains open.

\emph{Acknowledgments.---}%
This work is supported by Projects 12325501, 12247104, 12275263, and 12405047 of the National Natural Science Foundation of China and the Innovation Program for Quantum Science and Technology (under Grant No. 2021ZD0301900). Y.D. thanks the support from the Natural Science Foundation of Fujian Province of China (under Grant No. 2023J02032).

\emph{Data and code availability.---}%
Experimental datasets and superdense color-code circuits are publicly available via Refs.~\cite{google2025,he2025zuchongzhi,gidney2023color} (Zenodo records 13273331 and 10375289); the C++ cascade code and reproduction scripts are available upon reasonable request.

\bibliography{references}
\end{document}


\title{Supplemental Material:\texorpdfstring{\\}{ }Nishimori-Calibrated Decoding Cascades for Topological Quantum Codes}
\author{Tao Chen}%
\affiliation{
Hefei National Laboratory for Physical Sciences at the Microscale and Department of Modern Physics, University of Science and Technology of China, Hefei 230026, China}
\affiliation{Hefei National Laboratory, University of Science and Technology of China, Hefei 230088, China}

\author{Youjin Deng}%
\thanks{yjdeng@ustc.edu.cn}
\affiliation{
Hefei National Laboratory for Physical Sciences at the Microscale and Department of Modern Physics, University of Science and Technology of China, Hefei 230026, China}
\affiliation{Hefei National Laboratory, University of Science and Technology of China, Hefei 230088, China}

\author{Fusheng Chen}
\thanks{cfskaka@ustc.edu.cn}
\affiliation{
Hefei National Laboratory for Physical Sciences at the Microscale and Department of Modern Physics, University of Science and Technology of China, Hefei 230026, China}
\affiliation{Hefei National Laboratory, University of Science and Technology of China, Hefei 230088, China}
\affiliation{Shanghai Research Center for Quantum Science and CAS Center for Excellence in Quantum Information and Quantum Physics, University of Science and Technology of China, Shanghai 201315, China}

\date{\today}
\maketitle

\section{Confidence and the Cost of Selective Decoding}
\label{sec:supp_s1}

\subsection{Posterior confidence and the correlated matching gap}
We consider memory experiments with one binary logical observable. For syndrome $s$, let $\mathcal{L}_\ell(s)$ contain the fault configurations with logical parity $\ell\in\{0,1\}$. Their total probabilities are $Z_\ell(s)=\sum_{E\in\mathcal{L}_\ell(s)}\Pr(E)$. When the detector error model (DEM) describes the physical noise, the exact maximum-likelihood decision $\hat\ell_{\mathrm{ML}}$ has posterior log-odds
\begin{equation}
F(s)=\ln\frac{Z_{\hat\ell_{\mathrm{ML}}}(s)}{Z_{1\oplus\hat\ell_{\mathrm{ML}}}(s)},\qquad
\Pr(\mathrm{fail}\mid F)=\frac{1}{1+e^F}.
\end{equation}
This matched-model condition is the decoding form of the Nishimori condition~\cite{nishimori1981,dennis2002}. The class free energies $-\ln Z_\ell$ include both the likelihood of individual fault configurations and their entropic multiplicity. A matching decoder approximates class costs using minimum-weight graph corrections (in natural-log likelihood units), returning a fast prediction $\hat\ell$ and complementary gap
\begin{equation}
g=w_{1\oplus\hat\ell}-w_{\hat\ell},
\end{equation}
where $w_\ell$ is the minimum graph weight in class $\ell$. For the surface-code construction below, $\hat\ell$ minimizes the weight on a shared graph and $g\geq 0$. Unlike the exact Nishimori identity for $F(s)$, calibration of the ground-state gap $g$ is an empirical property influenced by entropic path multiplicities. We quantify how closely this fast score predicts conditional logical failure by fitting
\begin{equation}
\Pr(\mathrm{fail}\mid g)\simeq\frac{1}{1+e^{ag}}.
\label{eq:supp_logistic}
\end{equation}
The value $a\simeq 1$ corresponds to approximate unit-slope calibration as a conditional failure predictor; $a<1$ means that the gap overstates confidence (overconfident), whereas $a>1$ is conservative (underconfident).

Two-pass correlated MWPM~\cite{pymatching2022,sparse2023,fowler2013corr} first matches on the decomposed graph, then uses the matched edges to update correlated weights for a second pass. Comparing logical classes requires the same second-pass graph for both classes. Forcing the parity independently before the first pass produces different weight updates; choosing the lighter class from those two runs increases the logical error rate by $40$--$50\%$ at $d=5$--$9$. We instead compute the gap in three steps:
\begin{enumerate}
\item Run the unforced first pass on the nominal graph and record its matched edges $M_1$.
\item Apply the weight updates from $M_1$ to both the ordinary second-pass graph $\mathcal{G}$ and its observable-augmented version $\mathcal{G}_{\mathrm{aug}}$.
\item Run the unforced second pass on $\mathcal{G}$ to obtain $\hat\ell$ and $w_{\hat\ell}$. On $\mathcal{G}_{\mathrm{aug}}$, force parity $1\oplus\hat\ell$ to obtain $w_{1\oplus\hat\ell}$.
\end{enumerate}
The prediction agrees with PyMatching's correlated decoder on $99.995$--$100\%$ of shots at $d=5$--$9$. Across the uniform-noise configurations in Table~\ref{tab:supp_theory}, the global calibration slope rises from $a_{\mathrm{uncorr}}=0.807$--$0.902$ (global fit $0.860\ [0.850,0.870]$) for uncorrelated matching to $a=0.936$--$1.027$ at $d\leq 9$ ($0.971\ [0.962,0.980]$ globally) for the shared-graph construction.

\subsection{Calibration near the decision boundary}
Define the signed gap $G=+g$ for a correct prediction and $G=-g$ for a logical failure. A constant-slope logistic calibration implies the detailed-balance (consistency) symmetry~\cite{richardson2008}
\begin{equation}
P_d(-G)=P_d(G)e^{-aG}.
\label{eq:supp_db}
\end{equation}
The corresponding signed posterior log-odds obey this identity with $a=1$ under the matched-model condition. For a matching gap, Eq.~\eqref{eq:supp_logistic} describes the calibration model tested against the measured error labels.

The errors retained by a confidence gate are controlled by the distribution near $G=0$. We extract its local slope as $a_{\mathrm{loc}}=2c_1$, where $c_1$ is the coefficient of $G$ in a quadratic fit to $\ln P_d(G)$; this coincides with the global calibration slope $a$ whenever constant-slope calibration holds over the relevant interval. A global logistic fit and a local quadratic fit probe different parts of the distribution; Table~\ref{tab:supp_theory} reports both.

Following the large-deviation description of matching gaps~\cite{chen2025,touchette2009}, $P_d(G)\asymp e^{-dI(G/d)}$ with a smooth rate function and a prefactor that varies slowly over a fixed interval around $G=0$. Under the local symmetry $I(-x)-I(x)=a_{\mathrm{loc}} x$, its even part has the expansion $I_{\mathrm{even}}(x)=I_0+I_2 x^2+O(x^4)$. This gives
\begin{equation}
\ln P_d(G)\simeq c_0+\frac{a_{\mathrm{loc}}}{2}G-\frac{G^2}{2\sigma_d^2},\qquad \sigma_d^2=\kappa(p)d+b(p),
\label{eq:supp_quad}
\end{equation}
where $\kappa=1/(2I_2)$ and $b$ describes the fitted finite-size offset. The next term from the rate-function expansion is of order $G^4/d^3$. The width $\sigma_d$ characterizes this local fit.

Free fits on $|G|\leq 8$ give local slopes $a_{\mathrm{loc}}=2c_1=0.93$--$1.02$ for $d\geq 7$. At uniform $p=0.003$ and $d=11,13$, the local values are $1.00$ and $1.01$, while the global logistic slopes are $1.08$ and $1.15$. We therefore use the local slope near $G=0$ for the boundary-density predictions and the global fit for calibration over the full gap range. Large-deviation scaling of matching gaps was established by Chen \emph{et al.}~\cite{chen2025} for postselection. Here the boundary distribution determines how many samples a cascade must send to a more accurate decoder, and how many errors remain among the accepted samples.

\subsection{Risk and workload at a fixed gate threshold}
A gate accepts the fast prediction when $g\geq\tau$ and sends the remaining samples to a slower decoder. Write $P_c$ for the fast decoder's error rate, $U(\tau)$ for the fraction sent onward, and $E_\res(\tau)$ for the probability of an accepted fast-decoder error. In the smooth signed-gap description, these are the integrals of $P_d(G)$ over $G<0$, $|G|<\tau$, and $G\leq -\tau$, respectively. Empirical error rates count failed predictions directly, including cost ties; the integrals describe the smooth density fitted to the gap histograms.

Completing the square in Eq.~\eqref{eq:supp_quad} (writing $a$ for $a_{\mathrm{loc}}$ below) gives a Gaussian with $\mu=a\sigma_d^2/2$. Integrating this approximation yields
\begin{equation}
\frac{U(\tau)}{P_c}\simeq\frac{\Phi[(\tau-\mu)/\sigma_d]-\Phi[(-\tau-\mu)/\sigma_d]}{\Phi(-\mu/\sigma_d)},\qquad
\frac{E_\res(\tau)}{P_c}\simeq\frac{\Phi[(-\tau-\mu)/\sigma_d]}{\Phi(-\mu/\sigma_d)},
\label{eq:supp_erfc}
\end{equation}
where $\Phi$ is the standard normal cumulative distribution function. These expressions include the curvature of the fitted boundary distribution.

For fixed $\tau$ and $a>0$, increasing $\sigma_d^2\propto d$ makes that curvature negligible over the relevant boundary interval. The local density then approaches a constant times $e^{a G/2}$. Integrating this exponential gives the fixed-threshold limits
\begin{equation}
\frac{U(\tau)}{P_c}\longrightarrow 2\sinh\!\left(\frac{a\tau}{2}\right),\qquad
\frac{E_\res(\tau)}{P_c}\longrightarrow e^{-a\tau/2}.
\label{eq:supp_sinh}
\end{equation}
At $a=1$ and $\tau=4$, the two ratios are $7.25$ and $0.135$. They express the statistical trade-off behind selective decoding: raising the threshold reduces accepted errors while increasing the number of samples sent to the slow stage.

Once calibrated, the logistic relation $q(g)=\Pr(\mathrm{fail}\mid g)=(1+e^{ag})^{-1}$ also gives a direct risk estimate from the observed unsigned gaps:
\begin{equation}
E_\res(\tau)=\mathbb{E}[\mathbf{1}_{g\geq\tau}q(g)],\qquad
\widehat{E}_\res(\tau)=\frac{1}{N}\sum_{i:g_i\geq\tau}\frac{1}{1+e^{ag_i}}.
\end{equation}
After calibration of $a$, this estimate uses the gaps alone. Its mean equals the accepted error probability under the stated calibration model.

\subsection{Predictions at held-out code distances}
We fix the boundary slope at $a=1$ and fit $\sigma_d^2$ at each training distance $d\leq 9$ by Poisson regression on the signed-gap histogram over $|G|\leq 8$, with bin width $0.25$. We then fit $\sigma_d^2=\kappa d+b$ using those distances and extrapolate to $d=11,13$. Equation~\eqref{eq:supp_erfc} predicts the ratios at these held-out distances without additional fitting.

Table~\ref{tab:supp_predict} compares the predictions with the measured probabilities. The predicted $U(\tau)/P_c$ differs from the held-out measurements by at most about $13\%$ at $\tau=4$ and $15\%$ at $\tau=8$. By contrast, the fixed-$a=1$ Gaussian model systematically underestimates $E_\res(4)/P_c$ across all $14$ rows (by up to $2.2\times$ at $d=5$ and $27\%$ at held-out $d=11$ under SI1000 $p=0.002$), reflecting both mild global overconfidence under SI1000 ($a\approx 0.95$) and slight left-tail non-Gaussian skewness. At $\tau=4$, the fixed-threshold limit gives $e^{-\tau/2}=0.135$, compared with measured ratios of $0.094$--$0.156$. Table~\ref{tab:supp_theory} separately reports the free local fits: its quadratic predictions use the local slope $a_{\mathrm{loc}}=2c_1$ and $\sigma_d^2$, while the column labeled ``lin.'' uses $2\sinh(a\tau/2)$ with the global logistic slope $a$.

\subsection{Sufficient-risk gate threshold and vanishing slow-stage cost}
Let $A_d=\{g\geq\tau\}$ and $D_d=\{g<\tau\}$ be the accepted and deferred sets. Denote failure of the fast and slow decoders by $F_c$ and $F_s$, and let $P_s=\Pr(F_s)$ be the slow decoder's error rate when applied to the full sample distribution. The cascade obeys the exact event bound
\begin{equation}
P_{\mathrm{casc}}=\Pr(F_c\cap A_d)+\Pr(F_s\cap D_d)\leq E_\res(\tau)+P_s.
\label{eq:supp_bound}
\end{equation}
Suppose we require the committed fast-stage error not to exceed a fraction $\eta>0$ of the slow decoder's error rate, $E_\res(\tau)\leq\eta P_s$ [so that $P_{\mathrm{casc}}\leq(1+\eta)P_s$], while minimizing the expected decoding time $\mathbb{E}[T]=T_f+U(\tau)T_s$. Because $U(\tau)$ increases monotonically with $\tau$ whereas $E_\res(\tau)$ decreases monotonically, the minimum workload under this bound is achieved at equality, $E_\res(\tau^*)=\eta P_s$. Inverting the finite-$d$ Gaussian approximation of Eq.~\eqref{eq:supp_erfc} gives the threshold within the Gaussian approximation:
\begin{equation}
\tau^*(\eta)=-\mu-\sigma_d\,\Phi^{-1}\!\left[\eta\,\frac{P_s}{P_c}\,\Phi\!\left(-\frac{\mu}{\sigma_d}\right)\right],\qquad \mu=\frac{a\sigma_d^2}{2}.
\label{eq:supp_tau_exact}
\end{equation}
Expanding the normal tails in Eq.~\eqref{eq:supp_erfc} gives $E_\res(\tau)/P_c\approx e^{-a\tau/2}\,e^{-\tau^2/(2\sigma_d^2)}\,[1+2\tau/(a\sigma_d^2)]^{-1}$. Thus, in the fixed-threshold large-variance regime where quadratic curvature is negligible ($\sigma_d^2\gg(\tau^*)^2$ as well as $\sigma_d^2\gg\tau^*$), substituting the exponential limit $E_\res(\tau)/P_c\simeq e^{-a\tau/2}$ from Eq.~\eqref{eq:supp_sinh} yields the closed-form threshold and deferred fraction
\begin{equation}
\tau^*(\eta)\simeq\frac{2}{a}\ln\!\left(\frac{P_c}{\eta P_s}\right),\qquad
U(\tau^*)\simeq P_c\left(\frac{P_c}{\eta P_s}-\frac{\eta P_s}{P_c}\right).
\label{eq:supp_tau_asymp}
\end{equation}
Alternatively, minimizing the unconstrained Lagrangian $L(\tau)=E_\res(\tau)+\lambda U(\tau)$ with fixed latency weight $\lambda>0$ sets $P_d(-\tau)=\lambda[P_d(\tau)+P_d(-\tau)]$, which by Eq.~\eqref{eq:supp_db} immediately recovers Chow's reject rule~\cite{chow1970}, $(1+e^{a\tau^*})^{-1}=\lambda$, or $\tau^*=(1/a)\ln[(1-\lambda)/\lambda]$. Whereas Chow's rule assumes a distance-independent per-error penalty (yielding a fixed $\tau^*$), fault-tolerant quantum memory targets a fractional error overhead relative to the exponentially decaying $P_s$, which requires the constrained form and drives $\tau_d\propto d$ asymptotically. Given $P_c/P_s$, Eq.~\eqref{eq:supp_tau_asymp} replaces an empirical cutoff with an interpretable, transferable tolerance $\eta$: for the surface code ($a\simeq 1$, $P_c/P_s\approx 1.5$--$2.0$, and $\eta\approx 0.25$), Eq.~\eqref{eq:supp_tau_asymp} gives $\tau^*\approx 3.6$--$4.2$ ($\tau=4$, close to Libra's $20\,\mathrm{dB}=\ln 100\approx 4.61$~\cite{jones2024}); for the triangular color code at $p=10^{-3}$ ($P_c/P_s\approx 20$--$69$ at $d=7$--$9$), Eq.~\eqref{eq:supp_tau_asymp} with $a\simeq 1$ gives $\tau^*\approx 7.4$--$9.9$ at $\eta=0.5$ ($\tau^*\approx 6.0$--$10.9$ across $\eta\in[0.3,1.0]$), while finite-$d$ Gaussian curvature and the mildly conservative superdense slope $a\approx 1.16$--$1.18$ further reduce $E_\res$ at our operating choice $\tau=8$.

For thresholds that grow linearly with distance ($\tau_d=td$), $\tau_d^2/\sigma_d^2\propto d\to\infty$ invalidates the zero-curvature approximation of Eq.~\eqref{eq:supp_tau_asymp}, and we must use the full rate function. Consider a code family below the fast decoder's threshold ($p<p_{\mathrm{th},c}$) with
\begin{equation}
P_c=e^{-dr_c+o(d)},\qquad P_s=e^{-dr_s+o(d)},\qquad r_s\geq r_c>0.
\end{equation}
Assume that $G/d$ has a differentiable convex rate function $I$, with a unique minimum $I(x_*)=0$ at $x_*>0$, and that its boundary slope satisfies $I'(0)=-a/2$ with $a>0$ (from local detailed balance $I(-x)-I(x)=ax$). Then $r_c=I(0)$. For a threshold $\tau_d=td$ with $0<t<x_*$, large-deviation scaling gives
\begin{equation}
E_\res(td)=e^{-dI(-t)+o(d)},\qquad U(td)=e^{-dI(t)+o(d)}.
\label{eq:supp_ld}
\end{equation}
Thus $I(-t)>r_s$ suppresses the accepted fast errors below the slow decoder's error rate, while $I(t)>0$ makes the deferred fraction vanish exponentially.

Convexity provides a simple, shape-independent sufficient condition. The tangent at the origin gives
\begin{equation}
I(-t)\geq r_c+\frac{a t}{2},\qquad I(t)\geq r_c-\frac{a t}{2},\qquad x_*\geq\frac{2r_c}{a}.
\end{equation}
If $r_s<2r_c$, choose any $0<\delta<2r_c-r_s$ and set $t=2(r_s-r_c+\delta)/a$. This choice lies below $x_*$ and yields
\begin{equation}
\frac{E_\res(\tau_d)}{P_s}\leq e^{-\delta d+o(d)},\qquad U(\tau_d)\leq e^{-(2r_c-r_s-\delta)d+o(d)}.
\label{eq:supp_decay}
\end{equation}
Together with Eq.~\eqref{eq:supp_bound}, Eq.~\eqref{eq:supp_decay} implies $P_{\mathrm{casc}}\leq(1+\eta)P_s$ for any fixed $\eta>0$ at sufficiently large $d$. In terms of the suppression factors $P_j\propto\Lambda_j^{-(d+1)/2}$, the sufficient condition is $\Lambda_s<\Lambda_c^2$, the cascade analogue of Forney's erasure-exponent trade-off~\cite{forney1968} and the postselection condition $b\geq 2$ of Ref.~\cite{chen2025}. Importantly, every slow-decoder suppression factor strictly below $\Lambda_c^2$ can be retained while deferrals decay exponentially; $\Lambda_c^2$ is a convexity-guaranteed lower bound on the maximal \emph{retainable} suppression factor $\Lambda_c^{b_{\max}}$, where $b_{\max}=I(-x_*)/I(0)=a x_*/r_c\geq 2$, rather than an upper bound. Curvature of $I$ strictly widens this feasible range: for example, under the quadratic (Gaussian) rate function $I(x)=I_2(x-x_*)^2$ with $x_*=a/(4I_2)$ and $r_c=I_2 x_*^2$, taking $t\to x_*^-$ gives $I(t)\to 0^+$ while $I(-t)\to I(-x_*)=4I_2 x_*^2=4r_c$, allowing any slow decoder with $\Lambda_s<\Lambda_c^4$ to be retained. Note that this derivation assumes $r_c>0$, i.e., operation below the fast decoder's threshold $p_{\mathrm{th},c}$.

Let $T_f$ be the time spent on the fast gate and $T_s$ the additional time spent on the slow stage. The mean time is
\begin{equation}
\mathbb{E}[T]=\mathbb{E}[T_f]+U(\tau_d)\,\mathbb{E}[T_s\mid D_d].
\end{equation}
When the conditional slow-stage cost grows at most polynomially with $d$, Eq.~\eqref{eq:supp_decay} makes its contribution vanish exponentially. More generally, even for an exponential-time search decoder with conditional cost $\mathbb{E}[T_s\mid D_d]\asymp e^{\gamma d}$ ($\gamma\geq 0$, such as worst-case hypergraph search), the expected slow-stage overhead vanishes exponentially whenever $I(t)>\gamma$ and $I(-t)>r_s$; by the tangent bounds above, a rate-function-independent sufficient condition is $r_s<2r_c-\gamma$ [setting $t=2(r_s-r_c+\delta)/a$ with $0<\delta<2r_c-r_s-\gamma$]. The asymptotic cost is then set by the fast gate evaluated at the chosen threshold (noting that growing $\tau_d\propto d$ also requires scaling $\capw>\tau_d$ in tandem). Note that for a fixed distance-independent threshold $\tau$, $E_\res(\tau)/P_c\to e^{-a\tau/2}$ remains a constant fraction of $P_c$, so the asymptotic suppression factor eventually reverts to $\Lambda_c$ once $(\Lambda_s/\Lambda_c)^{(d+1)/2}\gtrsim e^{a\tau/2}$ (around $d\approx 40$ for our surface-code ratios at $\tau=4$, and near $d\gtrsim 9$--$11$ for the color code at $p=10^{-3}, \tau=8$). For the finite distances in Table~\ref{tab:supp_theory}, $\tau=4$ leaves $0.09$--$0.16$ of the correlated-matching errors among the accepted samples. Gate timings for the implemented boundary caps are reported in Table~\ref{tab:supp_gate_cost}.

\section{Surface-Code Decoder and Reference Implementations}
\label{sec:supp_s2}

\subsection{Capping the complementary gap}
\label{sec:supp_cap}
The gate needs to determine whether $g$ exceeds a threshold, so large gaps need not be evaluated in full. We implement this test on the fixed Pass-2 matching graph of Sec.~\ref{sec:supp_s1}. In its augmented form, the logical observable is represented by a detector node $v_{\mathrm{obs}}$ connected to the fault edges that flip the observable. An uncapped solve for the opposite logical parity can explore a large part of the $O(d^3)$ spacetime graph, even when the original prediction is reliable.

We add a direct edge of weight $\capw$ from $v_{\mathrm{obs}}$ to the boundary. A correction in the opposite class can then either use the original graph or use this edge together with a correction in the primary class. Its minimum weight is therefore $\min(w_{1\oplus\hat\ell},w_{\hat\ell}+\capw)$, which gives $g_{\mathrm{cap}}=\min(g,\capw)$ on the fixed graph. The shortcut limits the extra weight that the matching search must resolve. Choosing $\tau<\capw$ preserves the accept-or-defer decision and keeps capped values away from the threshold. All surface-code benchmarks use $\tau=4$ and $\capw=5$. Table~\ref{tab:supp_gate_cost} compares the cost of this gate with correlated MWPM and an uncapped gap calculation; it also includes $\capw=4.5$.

\subsection{Candidate generation, circuit-fault scoring, and escalation}
Surface-code records with $g<4$ enter a second stage that generates and combines candidate corrections in both logical classes. This stage uses $K=10$ matching models and proceeds as follows:
\begin{enumerate}
\item \emph{Generate candidates in both classes.} The models comprise the nominal prior and $K-1$ perturbed priors, $p_e^{(k)}=\mathrm{clip}(p_e e^{\sigma z_{e,k}},10^{-9},0.45)$ with $z_{e,k}\sim\mathcal{N}(0,1)$ and $\sigma=1$. Each model reuses the nominal Pass-1 matching and finds a minimum-weight graph correction in each logical class $\ell\in\{0,1\}$. One further reweighting pass is directed toward the current lowest-cost candidate in each class.
\item \emph{Combine candidates.} We form connected components of the symmetric difference between candidate edge sets and use the matching-synthesis procedure of Ref.~\cite{jones2024} to combine cost-reducing changes within each logical class.
\item \emph{Score the circuit faults.} A single circuit fault can produce several matching edges. We therefore score each fixed candidate edge set by finding the least costly combination of compatible DEM mechanisms that reproduces its detector parities and logical class without double-counting shared edges. Edges linked by a shared mechanism are grouped together, and the minimum-cost cover in each group is found by branch-and-bound integer programming (with a $10^5$-node search cap per group; duplicate synthesized candidates are deduplicated before pooling). Within this fixed candidate and DEM-mechanism set, these cover costs $C_{\ell,m}$ differ from additive graph-edge scores on $9$--$26\%$ of deferred records and agree with Tesseract's DEM scores on all tested records.
\item \emph{Pool the candidate probabilities.} For each class, we sum the Boltzmann weights of distinct synthesized candidates and return $\hat\ell=\arg\min_\ell[-\ln\sum_m e^{-C_{\ell,m}}]$, retaining $C_\ell=\min_m C_{\ell,m}$ for the next decision.
\end{enumerate}

\emph{Escalation to a larger ensemble.---}%
Records with $|C_1-C_0|\geq\tau_2=2$ keep the second-stage prediction, while the remaining records are passed to a 60-member synthesis ensemble: the C++ Libra implementation of Sec.~\ref{sec:supp_libra} with its internal gap gate disabled. Analogous to Eq.~\eqref{eq:supp_bound}, the three-stage cascade obeys the union bound $P_{\mathrm{casc}}\leq E_1+E_2+P_3$, where $E_1=\Pr(F_1\cap A_1)$ and $E_2=\Pr(F_2\cap A_2)$ are the committed errors of Tiers~1 and~2 and $P_3$ is the Tier-3 error rate; here Tier~2 acts as a high-deferral acceleration layer whose escalation cutoff $\tau_2=2$ is set empirically. Across the timing benchmarks in Tables~\ref{tab:supp_latency} and~\ref{tab:supp_pareto}, this third stage receives up to $2.7\%$ of records (zero calls observed in $20{,}000$ timed SI1000 $p=0.002$ samples at $d\geq 13$). On the Willow dataset, the fraction is $2\%$ at $d=7, t=10$, increasing to $25$--$67\%$ in deep records with $t\gg d$.

\emph{Comparison with a larger fixed second stage.---}%
We also test a two-stage variant with $K=40$, $\sigma=1$, and no third-stage escalation. At uniform $p=0.003$ and SI1000 $p=0.0015$, increasing $K$ from $10$ to $40$ changes $\Lambda/\Lambda_{\mathrm{corr}}$ from $1.083$ to $1.139$ and from $1.007$ to $1.125$, compared with $1.090$ and $1.108$ for the three-stage cascade and $1.135$ and $1.113$ for 60-member Libra. At higher noise rates (Table~\ref{tab:supp_pareto}), the fixed $K=40$ ensemble takes longer than the three-stage cascade while giving similar error rates; at $d=13$, the cascade's error rate ranges from $2\%$ below to $9\%$ above Libra's with $\sim2.2\times$ lower mean runtime.

\subsection{Libra and Tesseract reference implementations}
\label{sec:supp_libra}
The Libra baseline is a separate C++ implementation of Ref.~\cite{jones2024}. It evaluates an uncapped complementary gap using two forced-parity correlated decodes on the unperturbed augmented graph and defers records with gaps below $\ln 100\simeq 4.61$ ($20\,\mathrm{dB}$). Matched edges are converted to hyperedges using Harmony's maximum-weight pairing~\cite{shutty2024}, followed by two synthesis passes over $s=60$ members (alternating $\sigma$ between $\ln 2$ and $\ln 4$) scored with unperturbed hyperedge weights. On identical Willow records, its logical failure counts are $1$--$4\%$ higher than Google's published Libra predictions (Table~\ref{tab:supp_willow_reimpl}).

\emph{Libra with a capped gate.---}%
Because Libra's gate also only tests whether the gap exceeds a threshold, the cap of Sec.~\ref{sec:supp_cap} applies to it unchanged: we add the shortcut edge with $\capw=5.5>\ln 100$ to the unperturbed augmented graph on which Libra computes its gap. Deferred records have $g<\ln 100<\capw$, so their forced solutions never use the shortcut, and the ensemble stage sees exactly the same inputs. On $3.05\times10^6$ records (simulation and all $t=10,30$ Willow runs) the capped and uncapped versions agree on every prediction and every deferral (Table~\ref{tab:supp_libra_cap}). The cap reduces Libra's mean runtime by $2.9\times$ at $d=11$ and $35\times$ at $d=25$ under SI1000 $p=0.002$ ($1.9\times$ and $22\times$ under uniform $p=0.005$), where the uncapped gap dominates the cost. Where many records are deferred (SI1000 $p=0.004$, $d\leq 5$, and Willow), the ensemble dominates and the speedup is $0.98$--$1.25\times$. This comparison tests our cap within our reimplementation; it makes no claim about Google's Libra code.

Tesseract~\cite{beni2025} uses beam width $20$, beam climbing, no revisits, a priority-queue limit of $10^6$, and $21$ detector orderings. At $d=3$, its logical error rate differs by $1.2$--$3.2\%$ from exact maximum-likelihood class decoding in the tested settings.

\section{Surface-Code Simulation and Timing Protocols}
\label{sec:supp_s3}

\emph{Noise models.---}%
Uniform depolarizing benchmarks use Stim's rotated surface-code memory-$Z$ circuits with $d$ rounds, applying error rate $p$ to two-qubit gates, pre-round data-qubit idling, measurements, and resets. SI1000 benchmarks use the superconducting circuit noise model of Ref.~\cite{gidney2021honeycomb}.

\begin{figure*}[tb]
\includegraphics[width=\textwidth]{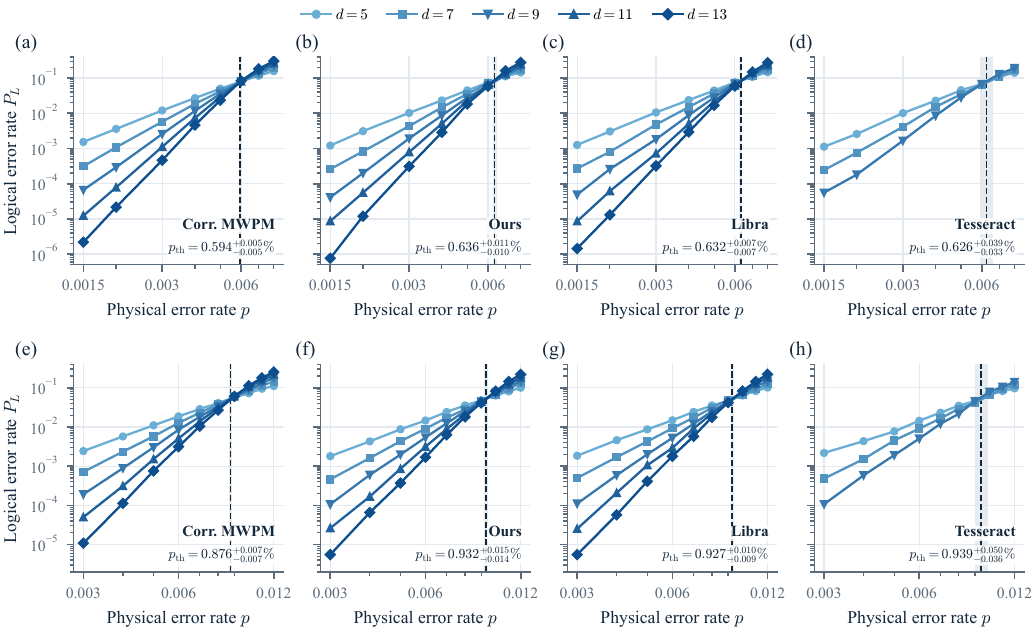}
\caption{Surface-code threshold crossings for four decoders under SI1000 circuit noise [(a)--(d)] and uniform depolarizing circuit noise [(e)--(h)]. Distances are $d=5$--$13$ for matching-based decoders and $d=5$--$9$ for Tesseract. Vertical dashed lines and gray bands show fitted thresholds and $95\%$ bootstrap confidence intervals.}
\label{fig:supp_thresholds}
\end{figure*}

\emph{Logical error rates and thresholds.---}%
Each operating point is sampled until $100$ logical failures are observed ($400$ failures near threshold crossings), subject to a $2\times 10^7$-shot budget per decoder at the lowest-error operating point (SI1000 $p=0.0015, d=13$, where $16$--$29$ failures are observed; Table~\ref{tab:supp_pareto}). In the accuracy scans, each decoder configuration is sampled independently until its target count or shot budget is reached; by contrast, all latency benchmarks (Tables~\ref{tab:supp_latency} and~\ref{tab:supp_pareto}), capped-vs-uncapped Libra checks (Table~\ref{tab:supp_libra_cap}), and experimental hardware reanalyses decode identical syndrome records. We fit the circuit threshold using $P_L=A+Bx+Cx^2$ with $x=(p-p_{\mathrm{th}})d^{1/\nu}$ over $d=5$--$13$ for matching-based decoders and $d=5$--$9$ for Tesseract (Fig.~\ref{fig:supp_thresholds} and Table~\ref{tab:supp_threshold}). Below threshold, we convert $P_L$ to the error probability per cycle $\varepsilon_d=[1-(1-2P_L)^{1/d}]/2$ and fit $\ln\varepsilon_d=c-\frac{d+1}{2}\ln\Lambda$ by weighted least squares over $d=7$--$13$ (Table~\ref{tab:supp_lambda}), obtaining $95\%$ intervals by Poisson bootstrap.

\emph{Decoding time.---}%
Timings measure C++ execution (compiled with \texttt{g++ -O3 -march=native -std=c++20 -DNDEBUG} directly against PyMatching's C++ Sparse Blossom and Stim sources, using PyMatching's default integer weight discretization via \texttt{normalising\_constant}) on one pinned core of an x86-64 server, excluding Python overhead, using $10{,}000$--$20{,}000$ records ($200$ for Tesseract). Correlated MWPM, the cascade, and our Libra implementation are timed on identical records within the same process (Tables~\ref{tab:supp_latency} and~\ref{tab:supp_pareto}).

\begin{table*}[tb]
\caption{Statistics of the correlated and uncorrelated matching gaps. $P_c$ is the correlated-MWPM logical error rate, $a$ is the fitted global logistic calibration slope for the shared-graph correlated gap, and $a_{\mathrm{uncorr}}$ is the corresponding slope for uncorrelated MWPM ($95\%$ profile-likelihood intervals; overflow bin $g\geq 12$ excluded; global uniform-noise fits give $a_{\mathrm{uncorr}}=0.860\ [0.850,0.870]$ and $a=0.971\ [0.962,0.980]$). The quadratic log-density fit on $|G|\leq 8$ gives the local boundary slope $a_{\mathrm{loc}}=2c_1$ and variance $\sigma_d^2$. Columns marked ``quad.'' use these local fit parameters; ``lin.'' uses $2\sinh(a\tau/2)$ with the global slope $a$.}
\label{tab:supp_theory}
\scriptsize\setlength{\tabcolsep}{1.5pt}
\begin{ruledtabular}
\begin{tabular}{llcccccccc}
Noise & $d$ & $P_c$ & $a_{\mathrm{uncorr}}$ [95\% CI] & $a$ [95\% CI] & $2c_1$ & $\sigma_d^2$ & $U(4)/P_c$ & $U(8)/P_c$ & $E_\res(4)/P_c$ \\
 & & & & & & & (obs./quad.) & (obs./quad./lin.) & \\
\hline
SI1000 $p=0.002$ & 5 & $3.64\mathrm{e}{-03}$ & --- & $0.956$ [$0.938,0.974$] & $1.102$ & $17.0$ & $7.56/8.31$ & $32.2/32.1/45.7$ & $0.156$ \\
SI1000 $p=0.002$ & 7 & $1.08\mathrm{e}{-03}$ & --- & $0.944$ [$0.926,0.962$] & $1.017$ & $29.9$ & $6.88/7.37$ & $34.7/34.5/43.6$ & $0.149$ \\
SI1000 $p=0.002$ & 9 & $2.89\mathrm{e}{-04}$ & --- & $0.947$ [$0.929,0.965$] & $1.000$ & $41.5$ & $6.77/7.20$ & $37.4/37.4/44.2$ & $0.148$ \\
SI1000 $p=0.002$ & 11 & $7.82\mathrm{e}{-05}$ & --- & $0.958$ [$0.940,0.976$] & $0.978$ & $56.3$ & $6.54/6.93$ & $37.4/38.0/46.2$ & $0.139$ \\
Uniform $p=0.003$ & 5 & $2.36\mathrm{e}{-03}$ & $0.902$ [$0.877,0.927$] & $1.016$ [$0.998,1.034$] & $1.113$ & $21.9$ & $8.34/8.66$ & $39.7/40.3/58.2$ & $0.108$ \\
Uniform $p=0.003$ & 7 & $7.37\mathrm{e}{-04}$ & $0.893$ [$0.868,0.918$] & $0.998$ [$0.980,1.017$] & $1.006$ & $49.6$ & $7.08/7.31$ & $39.8/40.7/54.2$ & $0.110$ \\
Uniform $p=0.003$ & 9 & $1.83\mathrm{e}{-04}$ & $0.879$ [$0.854,0.904$] & $1.027$ [$1.009,1.045$] & $1.009$ & $67.0$ & $7.38/7.36$ & $44.7/44.5/60.7$ & $0.118$ \\
Uniform $p=0.003$ & 11 & $4.67\mathrm{e}{-05}$ & $0.890$ [$0.865,0.915$] & $1.076$ [$1.058,1.094$] & $0.999$ & $85.1$ & $7.44/7.24$ & $46.4/45.2/73.9$ & $0.118$ \\
Uniform $p=0.003$ & 13 & $1.17\mathrm{e}{-05}$ & $0.859$ [$0.834,0.884$] & $1.145$ [$1.109,1.180$] & $1.013$ & $92.6$ & $6.99/7.44$ & $46.4/48.3/97.4$ & $0.128$ \\
Uniform $p=0.005$ & 5 & $1.09\mathrm{e}{-02}$ & $0.865$ [$0.840,0.890$] & $0.960$ [$0.934,0.985$] & $0.991$ & $21.2$ & $7.08/6.93$ & $26.7/26.0/46.5$ & $0.094$ \\
Uniform $p=0.005$ & 7 & $5.87\mathrm{e}{-03}$ & $0.854$ [$0.829,0.879$] & $0.947$ [$0.929,0.965$] & $0.959$ & $31.6$ & $6.57/6.64$ & $29.1/29.0/44.1$ & $0.108$ \\
Uniform $p=0.005$ & 9 & $3.12\mathrm{e}{-03}$ & $0.827$ [$0.802,0.852$] & $0.936$ [$0.918,0.954$] & $0.947$ & $39.9$ & $6.42/6.51$ & $30.1/30.5/42.3$ & $0.109$ \\
Uniform $p=0.005$ & 11 & $1.55\mathrm{e}{-03}$ & $0.807$ [$0.782,0.832$] & $0.946$ [$0.928,0.964$] & $0.940$ & $51.6$ & $6.37/6.43$ & $32.1/32.1/43.9$ & $0.113$ \\
Uniform $p=0.005$ & 13 & $7.62\mathrm{e}{-04}$ & $0.821$ [$0.796,0.846$] & $0.949$ [$0.931,0.967$] & $0.930$ & $67.5$ & $6.39/6.31$ & $33.3/33.1/44.5$ & $0.117$ \\
\end{tabular}
\end{ruledtabular}
\end{table*}

\begin{table*}[tb]
\caption{Predictions at held-out code distances. The boundary slope is fixed at $a=1$, and $\sigma_d^2=\kappa d+b$ is fitted using only $d\leq 9$ to predict the ratios at $d=11,13$ without additional fitting. Fitted $\sigma_d^2$ values differ slightly from Table~\ref{tab:supp_theory} because here the linear slope is fixed at $a=1$ rather than fitted freely as $2c_1$.}
\label{tab:supp_predict}
\footnotesize\setlength{\tabcolsep}{4pt}
\begin{ruledtabular}
\begin{tabular}{llcccccc}
Noise & $d$ & Set & $\sigma_d^2$ fit / pred. & $U(4)/P_c$ obs. / pred. & $U(8)/P_c$ obs. / pred. & $E_\res(4)/P_c$ obs. / pred. & Failures \\
\hline
SI1000 $p=0.002$ & 5 & fit & $21.1/21.2$ & $7.56/7.04$ & $32.2/26.8$ & $0.156/0.071$ & 2585 \\
SI1000 $p=0.002$ & 7 & fit & $31.6/31.4$ & $6.88/7.16$ & $34.7/33.3$ & $0.149/0.086$ & 2171 \\
SI1000 $p=0.002$ & 9 & fit & $41.5/41.6$ & $6.77/7.20$ & $37.4/37.4$ & $0.148/0.096$ & 2020 \\
SI1000 $p=0.002$ & 11 & held out & $49.8/51.8$ & $6.54/7.22$ & $37.4/40.2$ & $0.139/0.102$ & 2345 \\
Uniform $p=0.003$ & 5 & fit & $29.9/30.1$ & $8.34/7.15$ & $39.7/32.7$ & $0.108/0.085$ & 2780 \\
Uniform $p=0.003$ & 7 & fit & $51.3/50.8$ & $7.08/7.22$ & $39.8/40.0$ & $0.110/0.101$ & 2476 \\
Uniform $p=0.003$ & 9 & fit & $71.3/71.5$ & $7.38/7.24$ & $44.7/43.7$ & $0.118/0.110$ & 2196 \\
Uniform $p=0.003$ & 11 & held out & $84.6/92.2$ & $7.44/7.25$ & $46.4/45.9$ & $0.118/0.115$ & 1401 \\
Uniform $p=0.003$ & 13 & held out & $105.4/112.9$ & $6.99/7.26$ & $46.4/47.4$ & $0.128/0.118$ & 352 \\
Uniform $p=0.005$ & 5 & fit & $20.7/21.1$ & $7.08/7.04$ & $26.7/26.7$ & $0.094/0.071$ & 2179 \\
Uniform $p=0.005$ & 7 & fit & $27.7/27.0$ & $6.57/7.12$ & $29.1/30.9$ & $0.108/0.081$ & 2180 \\
Uniform $p=0.005$ & 9 & fit & $32.5/32.9$ & $6.42/7.16$ & $30.1/34.0$ & $0.109/0.088$ & 2215 \\
Uniform $p=0.005$ & 11 & held out & $38.7/38.8$ & $6.37/7.19$ & $32.1/36.5$ & $0.113/0.093$ & 2465 \\
Uniform $p=0.005$ & 13 & held out & $44.8/44.7$ & $6.39/7.21$ & $33.3/38.4$ & $0.117/0.098$ & 2634 \\
\hline
\multicolumn{4}{l}{Fixed-threshold limit ($d\to\infty,\ a=1$)} & $7.25$ & $54.6$ & $0.135$ & \\
\end{tabular}
\end{ruledtabular}
\end{table*}

\begin{table*}[tb]
\caption{Surface-code circuit thresholds from the finite-size fit $P_L=A+Bx+Cx^2$, $x=(p-p_{\mathrm{th}})d^{1/\nu}$, over uniform $p=0.008$--$0.010$ and SI1000 $p=0.005$--$0.007$ ($d=5$--$13$ for matching-based decoders, $d=5$--$9$ for Tesseract).}
\label{tab:supp_threshold}
\footnotesize\setlength{\tabcolsep}{4pt}
\begin{ruledtabular}
\begin{tabular}{lcccccc}
Decoder & \multicolumn{3}{c}{Uniform} & \multicolumn{3}{c}{SI1000} \\
 & $p_{\mathrm{th}}$ (\%) [95\% CI] & $\nu$ & $\chi^2/\mathrm{dof}$ & $p_{\mathrm{th}}$ (\%) [95\% CI] & $\nu$ & $\chi^2/\mathrm{dof}$ \\
\hline
Correlated MWPM & $0.876$ [$0.869,0.883$] & $1.05$ & $1.33$ & $0.594$ [$0.589,0.599$] & $1.12$ & $0.66$ \\
Cascade (ours) & $0.932$ [$0.918,0.947$] & $1.05$ & $0.29$ & $0.636$ [$0.626,0.647$] & $1.14$ & $1.67$ \\
Libra ($s=60$) & $0.927$ [$0.918,0.937$] & $1.00$ & $1.39$ & $0.632$ [$0.624,0.638$] & $1.13$ & $1.08$ \\
Tesseract (beam 20) & $0.939$ [$0.903,0.988$] & $0.79$ & $2.16$ & $0.626$ [$0.593,0.665$] & $1.00$ & $1.02$ \\
\end{tabular}
\end{ruledtabular}
\end{table*}

\begin{table*}[tb]
\caption{Surface-code error-suppression factors $\Lambda$ fitted over $d=7$--$13$ for correlated MWPM, the three-stage cascade, and the Libra implementation of Sec.~\ref{sec:supp_libra} ($s=60$).}
\label{tab:supp_lambda}
\footnotesize\setlength{\tabcolsep}{4pt}
\begin{ruledtabular}
\begin{tabular}{llccccc}
Noise & $p$ & $\Lambda_{\mathrm{corr}}$ [95\% CI] & $\Lambda_{\mathrm{ours}}$ [95\% CI] & $\Lambda_{\mathrm{Libra}}$ [95\% CI] & $\Lambda_{\mathrm{ours}}/\Lambda_{\mathrm{corr}}$ & $\Lambda_{\mathrm{Libra}}/\Lambda_{\mathrm{corr}}$ \\
\hline
SI1000 & $0.0015$ & $6.33$ [$6.04,6.58$] & $7.01$ [$6.31,7.93$] & $7.04$ [$6.49,7.62$] & $1.108$ & $1.113$ \\
SI1000 & $0.002$ & $4.58$ [$4.40,4.79$] & $5.00$ [$4.66,5.34$] & $4.68$ [$4.43,4.89$] & $1.093$ & $1.021$ \\
SI1000 & $0.003$ & $2.86$ [$2.76,2.97$] & $2.96$ [$2.81,3.12$] & $3.13$ [$2.98,3.28$] & $1.034$ & $1.095$ \\
SI1000 & $0.004$ & $1.98$ [$1.94,2.01$] & $2.13$ [$2.05,2.21$] & $2.14$ [$2.08,2.19$] & $1.077$ & $1.083$ \\
SI1000 & $0.005$ & $1.50$ [$1.48,1.53$] & $1.54$ [$1.48,1.61$] & $1.61$ [$1.57,1.65$] & $1.025$ & $1.069$ \\
Uniform & $0.003$ & $4.89$ [$4.76,5.02$] & $5.33$ [$5.00,5.71$] & $5.55$ [$5.22,5.88$] & $1.090$ & $1.135$ \\
Uniform & $0.004$ & $3.40$ [$3.27,3.53$] & $3.66$ [$3.46,3.90$] & $3.73$ [$3.54,3.91$] & $1.075$ & $1.096$ \\
Uniform & $0.005$ & $2.43$ [$2.34,2.52$] & $2.80$ [$2.65,2.97$] & $2.64$ [$2.54,2.77$] & $1.151$ & $1.087$ \\
Uniform & $0.006$ & $1.97$ [$1.93,2.01$] & $2.15$ [$2.08,2.23$] & $2.16$ [$2.10,2.22$] & $1.092$ & $1.094$ \\
Uniform & $0.007$ & $1.61$ [$1.59,1.63$] & $1.73$ [$1.67,1.79$] & $1.77$ [$1.72,1.81$] & $1.074$ & $1.098$ \\
Uniform & $0.008$ & $1.37$ [$1.35,1.40$] & $1.43$ [$1.38,1.49$] & $1.48$ [$1.45,1.52$] & $1.044$ & $1.082$ \\
\end{tabular}
\end{ruledtabular}
\end{table*}

\begin{table*}[tb]
\caption{Single-core time per record ($\mu\mathrm{s}$, averaged over $5000$ records) for correlated MWPM, the capped gap gate ($\capw=4.5$ and $5.0$), and the uncapped gap calculation.}
\label{tab:supp_gate_cost}
\scriptsize\setlength{\tabcolsep}{3pt}
\begin{ruledtabular}
\begin{tabular}{llcccccc}
Noise model & $d$ & Corr. MWPM ($\mu\mathrm{s}$) & Cap $\capw=4.5$ ($\mu\mathrm{s}$) & Cap $\capw=5.0$ ($\mu\mathrm{s}$) & Uncapped ($\mu\mathrm{s}$) & Cap $5.0$ / Corr. & Uncap / Corr. \\
\hline
SI1000 $p=0.002$ & 3 & $1.3$ & $3.2$ & $3.3$ & $4.7$ & $2.52\times$ & $3.62\times$ \\
SI1000 $p=0.002$ & 5 & $6.5$ & $15.3$ & $15.8$ & $28.5$ & $2.45\times$ & $4.40\times$ \\
SI1000 $p=0.002$ & 7 & $17.6$ & $38.9$ & $40.1$ & $91.0$ & $2.28\times$ & $5.17\times$ \\
SI1000 $p=0.002$ & 9 & $40.6$ & $85.5$ & $86.4$ & $226.3$ & $2.13\times$ & $5.57\times$ \\
SI1000 $p=0.002$ & 11 & $80.3$ & $161.3$ & $163.9$ & $507.8$ & $2.04\times$ & $6.33\times$ \\
SI1000 $p=0.002$ & 13 & $144.9$ & $274.2$ & $279.1$ & $1069.8$ & $1.93\times$ & $7.38\times$ \\
SI1000 $p=0.002$ & 15 & $237.3$ & $434.3$ & $444.2$ & $2213.8$ & $1.87\times$ & $9.33\times$ \\
Uniform $p=0.003$ & 3 & $0.7$ & $2.2$ & $2.6$ & $3.6$ & $3.88\times$ & $5.25\times$ \\
Uniform $p=0.003$ & 5 & $4.9$ & $11.9$ & $13.2$ & $25.1$ & $2.70\times$ & $5.13\times$ \\
Uniform $p=0.003$ & 7 & $15.1$ & $34.2$ & $36.5$ & $81.7$ & $2.41\times$ & $5.39\times$ \\
Uniform $p=0.003$ & 9 & $35.8$ & $76.5$ & $80.3$ & $200.8$ & $2.24\times$ & $5.61\times$ \\
Uniform $p=0.003$ & 11 & $70.9$ & $151.4$ & $149.1$ & $444.5$ & $2.10\times$ & $6.27\times$ \\
Uniform $p=0.003$ & 13 & $127.9$ & $250.5$ & $253.6$ & $922.2$ & $1.98\times$ & $7.21\times$ \\
Uniform $p=0.003$ & 15 & $215.9$ & $402.6$ & $409.6$ & $1861.8$ & $1.90\times$ & $8.62\times$ \\
Uniform $p=0.005$ & 3 & $1.1$ & $3.5$ & $3.7$ & $4.5$ & $3.35\times$ & $4.01\times$ \\
Uniform $p=0.005$ & 5 & $8.6$ & $20.4$ & $21.1$ & $31.0$ & $2.45\times$ & $3.61\times$ \\
Uniform $p=0.005$ & 7 & $28.1$ & $64.7$ & $63.0$ & $106.6$ & $2.24\times$ & $3.79\times$ \\
Uniform $p=0.005$ & 9 & $68.8$ & $143.3$ & $146.6$ & $266.5$ & $2.13\times$ & $3.88\times$ \\
Uniform $p=0.005$ & 11 & $140.4$ & $278.3$ & $283.5$ & $603.3$ & $2.02\times$ & $4.30\times$ \\
Uniform $p=0.005$ & 13 & $260.3$ & $487.4$ & $501.2$ & $1271.1$ & $1.93\times$ & $4.88\times$ \\
Uniform $p=0.005$ & 15 & $440.0$ & $795.4$ & $820.0$ & $2587.1$ & $1.86\times$ & $5.88\times$ \\
\end{tabular}
\end{ruledtabular}
\end{table*}

\begin{table*}[tb]
\caption{Single-core decoding time per record, shown as mean / observed $99$th percentile in $\mu\mathrm{s}$, for correlated MWPM, the three-stage cascade ($\tau=4, \capw=5, K=10$, escalation to $60$ members when $|C_1-C_0|<2$), the Libra implementation of Sec.~\ref{sec:supp_libra} ($s=60$), and Tesseract (beam width $20$, $200$ records per point). $U(4)$ and esc. are the fractions sent to the second and third stages in percent across the $20{,}000$ timed records; entries of $0.00$ indicate zero observed deferrals or escalations in that $20{,}000$-record sample ($<0.005\%$).}
\label{tab:supp_latency}
\scriptsize\setlength{\tabcolsep}{2.5pt}
\begin{ruledtabular}
\begin{tabular}{llcccccc}
Noise model & $d$ & $U(4)$/esc. (\%) & Corr. MWPM ($\mu\mathrm{s}$) & Ours ($\mu\mathrm{s}$) & Libra ($\mu\mathrm{s}$) & Tesseract ($\mu\mathrm{s}$) & Speedup vs. Libra / vs. Tess. \\
\hline
SI1000 $p=0.002$ & 3 & $10.92/1.27$ & $0.9/6$ & $18.6/418$ & $53.8/509$ & $252/2113$ & $2.9\times/14\times$ \\
SI1000 $p=0.002$ & 5 & $2.82/0.53$ & $7.0/26$ & $42.0/660$ & $101.5/2070$ & $3803/18631$ & $2.4\times/90\times$ \\
SI1000 $p=0.002$ & 7 & $0.80/0.11$ & $17.8/48$ & $56.0/120$ & $161.1/3003$ & $21846/175673$ & $2.9\times/390\times$ \\
SI1000 $p=0.002$ & 9 & $0.22/0.035$ & $52.5/134$ & $137.1/288$ & $256.2/360$ & $71120/328110$ & $1.9\times/519\times$ \\
SI1000 $p=0.002$ & 11 & $0.035/0.010$ & $80.3/149$ & $172.1/296$ & $517.7/782$ & $244057/2270702$ & $3.0\times/1418\times$ \\
SI1000 $p=0.002$ & 13 & $0.010/0.00$ & $185.2/519$ & $345.3/640$ & $1091.8/1794$ & --- & $3.2\times/$--- \\
SI1000 $p=0.002$ & 15 & $0.005/0.00$ & $236.7/385$ & $447.9/664$ & $2235.3/3464$ & --- & $5.0\times/$--- \\
SI1000 $p=0.002$ & 17 & $0.00/0.00$ & $359.2/496$ & $694.3/975$ & $4674.0/7543$ & --- & $6.7\times/$--- \\
SI1000 $p=0.002$ & 19 & $0.00/0.00$ & $543.9/731$ & $1046.4/1416$ & $9973.9/19349$ & --- & $9.5\times/$--- \\
SI1000 $p=0.002$ & 21 & $0.00/0.00$ & $768.6/987$ & $1506.1/1964$ & $22513.5/43003$ & --- & $14.9\times/$--- \\
SI1000 $p=0.002$ & 23 & $0.00/0.00$ & $1078.7/1369$ & $2159.0/2833$ & $52479.7/98749$ & --- & $24.3\times/$--- \\
SI1000 $p=0.002$ & 25 & $0.00/0.00$ & $1485.0/2237$ & $2917.7/3608$ & $120753.1/219398$ & --- & $41.4\times/$--- \\
Uniform $p=0.005$ & 3 & $19.79/2.50$ & $1.1/6$ & $35.8/612$ & $74.6/638$ & $230/950$ & $2.1\times/6\times$ \\
Uniform $p=0.005$ & 5 & $8.00/1.63$ & $8.9/31$ & $102.9/2327$ & $222.5/2924$ & $8715/71790$ & $2.2\times/85\times$ \\
Uniform $p=0.005$ & 7 & $3.91/0.72$ & $28.5/72$ & $167.1/2385$ & $393.3/7200$ & $119550/553053$ & $2.4\times/716\times$ \\
Uniform $p=0.005$ & 9 & $1.93/0.29$ & $68.8/146$ & $258.9/4056$ & $671.7/16173$ & $501915/5139354$ & $2.6\times/1938\times$ \\
Uniform $p=0.005$ & 11 & $0.92/0.13$ & $189.8/389$ & $545.3/1041$ & $1265.7/30608$ & $1427675/13395690$ & $2.3\times/2618\times$ \\
Uniform $p=0.005$ & 13 & $0.53/0.090$ & $248.5/421$ & $628.8/947$ & $1568.3/2102$ & --- & $2.5\times/$--- \\
Uniform $p=0.005$ & 15 & $0.18/0.020$ & $511.6/895$ & $979.8/1697$ & $2751.2/4254$ & --- & $2.8\times/$--- \\
Uniform $p=0.005$ & 17 & $0.15/0.040$ & $672.6/985$ & $1436.2/2001$ & $5443.7/9133$ & --- & $3.8\times/$--- \\
Uniform $p=0.005$ & 19 & $0.080/0.010$ & $992.6/1401$ & $2017.0/2818$ & $11378.4/23387$ & --- & $5.6\times/$--- \\
Uniform $p=0.005$ & 21 & $0.060/0.00$ & $1460.7/1946$ & $2906.7/3987$ & $26780.2/56399$ & --- & $9.2\times/$--- \\
Uniform $p=0.005$ & 23 & $0.020/0.00$ & $2091.0/2725$ & $4142.4/5700$ & $61570.5/132883$ & --- & $14.9\times/$--- \\
Uniform $p=0.005$ & 25 & $0.020/0.00$ & $2905.8/3663$ & $5639.1/7968$ & $143532.1/298436$ & --- & $25.5\times/$--- \\
\end{tabular}
\end{ruledtabular}
\end{table*}

\begin{table*}[tb]
\caption{Boundary cap inside Libra. The Libra implementation of Sec.~\ref{sec:supp_libra} ($s=60$, $20\,\mathrm{dB}$ gate) is run uncapped and with a shortcut edge of weight $\capw=5.5>\ln 100$ on its gate graph, on identical records. On all $3{,}052{,}000$ records the two versions return the same prediction and the same accept-or-defer decision, so the deferred fraction and failure count apply to both. Times are mean C++ decoding time per record ($\mu\mathrm{s}$); the two decoders alternate chunk by chunk ($500$ records in simulation, $1000$ on Willow) in the same process on a shared, loaded server, so ratios are reliable but absolute times are higher than the pinned-core values of Table~\ref{tab:supp_latency}. Brackets give $95\%$ chunk-bootstrap intervals on the ratio of summed times. Simulated circuits use $d$ rounds; Willow rows pool all patches and both bases with the RL-optimized prior.}
\label{tab:supp_libra_cap}
\scriptsize\setlength{\tabcolsep}{3pt}
\begin{ruledtabular}
\begin{tabular}{lccccccc}
Setting & $d$ & Records & Deferred (\%) & Failures & Libra ($\mu\mathrm{s}$) & Libra + cap ($\mu\mathrm{s}$) & Speedup [$95\%$] \\
\hline
SI1000 $p=0.002$ & 3 & $10{,}000$ & $20.56$ & $98$ & $116$ & $109$ & $1.06\times$ [$0.95,1.19$] \\
SI1000 $p=0.002$ & 5 & $10{,}000$ & $4.46$ & $25$ & $175$ & $163$ & $1.07\times$ [$0.98,1.17$] \\
SI1000 $p=0.002$ & 7 & $10{,}000$ & $1.03$ & $14$ & $226$ & $135$ & $1.68\times$ [$1.49,1.94$] \\
SI1000 $p=0.002$ & 9 & $10{,}000$ & $0.24$ & $2$ & $470$ & $219$ & $2.15\times$ [$1.95,2.40$] \\
SI1000 $p=0.002$ & 11 & $10{,}000$ & $0.07$ & $0$ & $763$ & $265$ & $2.88\times$ [$2.62,3.24$] \\
SI1000 $p=0.002$ & 13 & $10{,}000$ & $0.00$ & $0$ & $1910$ & $526$ & $3.63\times$ [$3.30,3.94$] \\
SI1000 $p=0.002$ & 15 & $4{,}000$ & $0.00$ & $0$ & $3229$ & $737$ & $4.38\times$ [$4.05,4.72$] \\
SI1000 $p=0.002$ & 17 & $4{,}000$ & $0.00$ & $0$ & $7360$ & $1028$ & $7.16\times$ [$6.43,8.42$] \\
SI1000 $p=0.002$ & 19 & $2{,}000$ & $0.00$ & $0$ & $18717$ & $1792$ & $10.44\times$ [$8.36,13.78$] \\
SI1000 $p=0.002$ & 21 & $2{,}000$ & $0.00$ & $0$ & $37786$ & $1999$ & $18.90\times$ [$15.53,22.28$] \\
SI1000 $p=0.002$ & 23 & $2{,}000$ & $0.00$ & $0$ & $96646$ & $3295$ & $29.33\times$ [$24.36,35.97$] \\
SI1000 $p=0.002$ & 25 & $2{,}000$ & $0.00$ & $0$ & $169963$ & $4898$ & $34.70\times$ [$29.33,42.76$] \\
SI1000 $p=0.004$ & 5 & $20{,}000$ & $22.08$ & $466$ & $768$ & $759$ & $1.01\times$ [$0.98,1.04$] \\
SI1000 $p=0.004$ & 7 & $20{,}000$ & $13.69$ & $295$ & $2011$ & $1871$ & $1.07\times$ [$1.01,1.15$] \\
SI1000 $p=0.004$ & 9 & $20{,}000$ & $8.39$ & $141$ & $3174$ & $3009$ & $1.05\times$ [$0.97,1.15$] \\
SI1000 $p=0.004$ & 11 & $20{,}000$ & $5.28$ & $97$ & $5270$ & $4322$ & $1.22\times$ [$1.11,1.34$] \\
SI1000 $p=0.004$ & 13 & $20{,}000$ & $3.21$ & $70$ & $6958$ & $5582$ & $1.25\times$ [$1.09,1.42$] \\
Uniform $p=0.005$ & 3 & $10{,}000$ & $22.38$ & $146$ & $123$ & $122$ & $1.01\times$ [$0.97,1.05$] \\
Uniform $p=0.005$ & 5 & $10{,}000$ & $10.25$ & $94$ & $354$ & $321$ & $1.10\times$ [$1.04,1.17$] \\
Uniform $p=0.005$ & 7 & $10{,}000$ & $4.93$ & $40$ & $639$ & $581$ & $1.10\times$ [$1.03,1.16$] \\
Uniform $p=0.005$ & 9 & $10{,}000$ & $2.46$ & $15$ & $884$ & $712$ & $1.24\times$ [$1.19,1.30$] \\
Uniform $p=0.005$ & 11 & $10{,}000$ & $1.37$ & $14$ & $1848$ & $993$ & $1.86\times$ [$1.55,2.19$] \\
Uniform $p=0.005$ & 13 & $10{,}000$ & $0.69$ & $3$ & $2768$ & $1590$ & $1.74\times$ [$1.54,1.99$] \\
Uniform $p=0.005$ & 15 & $4{,}000$ & $0.22$ & $0$ & $5531$ & $1931$ & $2.87\times$ [$2.21,3.72$] \\
Uniform $p=0.005$ & 17 & $4{,}000$ & $0.10$ & $0$ & $8576$ & $2492$ & $3.44\times$ [$2.96,4.00$] \\
Uniform $p=0.005$ & 19 & $2{,}000$ & $0.05$ & $0$ & $22128$ & $3494$ & $6.33\times$ [$5.47,7.00$] \\
Uniform $p=0.005$ & 21 & $2{,}000$ & $0.00$ & $0$ & $50268$ & $6332$ & $7.94\times$ [$5.40,12.47$] \\
Uniform $p=0.005$ & 23 & $2{,}000$ & $0.00$ & $0$ & $100933$ & $5581$ & $18.08\times$ [$15.04,23.29$] \\
Uniform $p=0.005$ & 25 & $2{,}000$ & $0.00$ & $0$ & $209729$ & $9673$ & $21.68\times$ [$18.62,26.75$] \\
\hline
Willow, $t=10$ & 3 & $900{,}000$ & $53.99$ & $56680$ & $867$ & $856$ & $1.01\times$ [$0.99,1.03$] \\
Willow, $t=30$ & 3 & $900{,}000$ & $91.83$ & $168425$ & $4434$ & $4328$ & $1.02\times$ [$1.00,1.05$] \\
Willow, $t=10$ & 5 & $400{,}000$ & $24.50$ & $12448$ & $1837$ & $1832$ & $1.00\times$ [$0.97,1.03$] \\
Willow, $t=30$ & 5 & $400{,}000$ & $63.20$ & $43119$ & $14341$ & $14560$ & $0.98\times$ [$0.96,1.02$] \\
Willow, $t=10$ & 7 & $100{,}000$ & $11.41$ & $1361$ & $2280$ & $2067$ & $1.10\times$ [$1.04,1.18$] \\
Willow, $t=30$ & 7 & $100{,}000$ & $37.62$ & $5241$ & $22612$ & $22226$ & $1.02\times$ [$0.96,1.08$] \\
\end{tabular}
\end{ruledtabular}
\end{table*}

\begin{table*}[tb]
\caption{Surface-code accuracy and runtime at lower noise rates (uniform $p=0.003$, SI1000 $p=0.0015$) and higher noise rates (uniform $p=0.007$, SI1000 $p=0.004$), for $d=7$--$13$. ``Ours'' is the three-stage cascade; $K=40$ is a two-stage variant ($\sigma=1$) with no escalation. $U(4)$/esc. are measured on the $20{,}000$-record timing sample (entries of $0.00\%$ indicate $0/20{,}000$ observed events), whereas $P_L$ is accumulated until $\geq 100$ logical failures except where marked by $^\dagger$: at SI1000 $p=0.0015, d=13$, sampling reached the $2\times 10^7$-shot budget per decoder, yielding $88/4.05\times 10^7$ (Corr.), $29/2.01\times 10^7$ ($95\%$ Poisson CI $[0.96,2.07]\times 10^{-6}$, Libra), $16/2.11\times 10^7$ ($[0.43,1.23]\times 10^{-6}$, Ours), and $28/2.03\times 10^7$ ($K=40$) failures, so the cascade and Libra error rates overlap within statistical uncertainty.}
\label{tab:supp_pareto}
\footnotesize\setlength{\tabcolsep}{3.5pt}
\begin{ruledtabular}
\begin{tabular}{llccccccccc}
Noise & $d$ & $U(4)$/esc. & \multicolumn{4}{c}{$P_L$ ($10^{-3}$)} & \multicolumn{4}{c}{Mean / p99 latency ($\mu\mathrm{s}$)} \\
 & & & Corr. & Libra & Ours & $K=40$ & Corr. & Libra & Ours & $K=40$ \\
\hline
SI1000 $p=0.0015$ & 7 & $0.23\%/0.05\%$ & $0.312$ & $0.269$ & $0.259$ & $0.237$ & $13/36$ & $93/133$ & $34/74$ & $37/73$ \\
SI1000 $p=0.0015$ & 9 & $0.03\%/0.01\%$ & $0.0665$ & $0.0488$ & $0.041$ & $0.0462$ & $29/64$ & $200/300$ & $66/129$ & $66/127$ \\
SI1000 $p=0.0015$ & 11 & $0.00\%/0.00\%$ & $0.0123$ & $0.00854$ & $0.0086$ & $0.00677$ & $60/112$ & $434/648$ & $120/211$ & $117/205$ \\
SI1000 $p=0.0015^\dagger$ & 13 & $0.00\%/0.00\%$ & $0.00217$ & $0.00144$ & $0.000758$ & $0.00138$ & $100/171$ & $902/1361$ & $205/325$ & $198/315$ \\
SI1000 $p=0.004$ & 7 & $10.91\%/2.54\%$ & $18.6$ & $15$ & $14.7$ & $14.9$ & $42/99$ & $1127/10337$ & $492/10119$ & $850/9790$ \\
SI1000 $p=0.004$ & 9 & $6.92\%/1.49\%$ & $11.7$ & $8.8$ & $8.67$ & $8.76$ & $102/208$ & $2010/24162$ & $825/21762$ & $1483/22628$ \\
SI1000 $p=0.004$ & 11 & $4.03\%/0.86\%$ & $7.38$ & $5.02$ & $5.08$ & $5.28$ & $213/416$ & $2706/42774$ & $1184/14868$ & $1754/37704$ \\
SI1000 $p=0.004$ & 13 & $2.81\%/0.56\%$ & $4.62$ & $2.93$ & $2.87$ & $3.22$ & $373/638$ & $3924/70570$ & $1826/24266$ & $2567/68762$ \\
Uniform $p=0.003$ & 7 & $0.48\%/0.10\%$ & $0.713$ & $0.498$ & $0.459$ & $0.449$ & $15/43$ & $111/144$ & $46/96$ & $55/95$ \\
Uniform $p=0.003$ & 9 & $0.17\%/0.01\%$ & $0.191$ & $0.11$ & $0.106$ & $0.108$ & $36/82$ & $218/317$ & $87/169$ & $95/167$ \\
Uniform $p=0.003$ & 11 & $0.03\%/0.01\%$ & $0.0499$ & $0.0252$ & $0.0261$ & $0.025$ & $84/175$ & $449/676$ & $158/281$ & $158/273$ \\
Uniform $p=0.003$ & 13 & $0.01\%/0.00\%$ & $0.0108$ & $0.00552$ & $0.00553$ & $0.00435$ & $124/211$ & $915/1370$ & $283/893$ & $256/418$ \\
Uniform $p=0.007$ & 7 & $13.41\%/2.74\%$ & $23$ & $17.3$ & $17.2$ & $17$ & $44/102$ & $1376/10604$ & $587/10931$ & $1058/10315$ \\
Uniform $p=0.007$ & 9 & $10.55\%/1.97\%$ & $18.2$ & $12$ & $12.4$ & $12.2$ & $109/222$ & $2881/25067$ & $1178/24831$ & $2223/24759$ \\
Uniform $p=0.007$ & 11 & $7.68\%/1.35\%$ & $13.8$ & $9.1$ & $8.88$ & $9.15$ & $231/421$ & $4470/46796$ & $1910/46471$ & $3507/48524$ \\
Uniform $p=0.007$ & 13 & $5.97\%/0.98\%$ & $10.4$ & $5.74$ & $6.26$ & $6.19$ & $438/1110$ & $6693/80321$ & $2991/40404$ & $5380/89128$ \\
\end{tabular}
\end{ruledtabular}
\end{table*}

\section{Experimental Syndrome Data: Google Willow and USTC Zuchongzhi 3.2}
\label{sec:supp_s4}

\emph{Google Willow.---}%
We reanalyze the public surface-code memory records from Google's 105-qubit Willow processor~\cite{google2025} (Zenodo record 13273331, \texttt{google\_105Q\_surface\_code\_d3\_d5\_d7}), containing $14$ code regions ($9$ at $d=3$, $4$ at $d=5$, $1$ at $d=7$) measured in the $X$ and $Z$ bases for cycle counts $t\in[1,250]$, with $50{,}000$ shots per configuration ($2.1\times10^7$ shots total). All decoders use the RL-optimized DEM distributed with each run~\cite{sivak2024}. Following Ref.~\cite{google2025}, we extract the logical error per cycle by weighted least-squares fitting of $\ln[1-2P_L(t)]=\ln A+t\ln(1-2\varepsilon)$ over $t\geq 10$ with $1-2P_L>0.1$, averaging $\varepsilon_d$ across regions and bases with $95\%$ binomial-bootstrap intervals from $300$ resamples (Table~\ref{tab:supp_willow}; ensemble comparisons are in Tables~\ref{tab:supp_willow_ablation} and~\ref{tab:supp_willow_reimpl}).

We also evaluate gap calibration versus circuit length (Table~\ref{tab:supp_willow_calib}), comparing Willow records with matched-model SI1000 simulations at $p=0.004$. The decline in global $a$ with increasing $t/d$ occurs identically in the matched-model simulation. Physically, in an unwindowed circuit of depth $t\gg d$, a logical error can occur in any of $M\approx t/d$ nearly independent temporal blocks: the global complementary gap is governed by the minimum gap across those $M$ slices, whereas the cumulative logical failure probability grows roughly proportionally to $M$ (an entropic longitudinal path multiplicity), systematically depressing the fitted zero-intercept slope $a$ as $t/d$ increases. As a consequence, in deep unwindowed Willow runs ($t=50$--$250$), the fixed-threshold gate defers $43$--$93\%$ of shots and $25$--$67\%$ escalate to the third-stage Libra tier, further motivating $O(d)$-round sliding windows in streaming operation.

\begin{table*}[tb]
\caption{Decoding results on Google Willow memory records. $\varepsilon_d$ is the mean $\pm$ half-width of the $95\%$ bootstrap interval. Decoding times (mean / $99$th percentile) are measured on a single core for the $d=7, t=10$ $Z$-basis run ($^*$our C++ Libra implementation). For context, Ref.~\cite{google2025} also reports a trained neural-network decoder reaching $\Lambda=2.14\pm 0.02$ and $\varepsilon_7=0.143\pm 0.003\%$ on Willow.}
\label{tab:supp_willow}
\footnotesize\setlength{\tabcolsep}{4pt}
\begin{ruledtabular}
\begin{tabular}{lccccccc}
Decoder (RL prior) & $\varepsilon_3$ (\%) & $\varepsilon_5$ (\%) & $\varepsilon_7$ (\%) & $\Lambda_{3/5}$ & $\Lambda_{5/7}$ & $\Lambda_{\mathrm{fit}}$ & Time, $d=7, t=10$ ($\mu\mathrm{s}$) \\
\hline
Correlated MWPM (PyMatching) & $0.812\pm0.003$ & $0.425\pm0.001$ & $0.221\pm0.001$ & $1.91$ & $1.92$ & $1.91$ & $52/126$ \\
Google correlated MWPM & $0.760\pm0.003$ & $0.404\pm0.001$ & $0.210\pm0.001$ & $1.88$ & $1.92$ & $1.90$ & --- \\
Google Harmony & $0.732\pm0.003$ & $0.387\pm0.001$ & $0.206\pm0.001$ & $1.89$ & $1.88$ & $1.88$ & --- \\
\textbf{Cascade (ours)} & $0.737\pm0.003$ & $0.366\pm0.001$ & $0.179\pm0.001$ & $2.01$ & $2.05$ & $2.03$ & $515/11738$ \\
Google Libra & $0.714\pm0.003$ & $0.349\pm0.001$ & $0.171\pm0.001$ & $2.04$ & $2.04$ & $2.04$ & $1124/12024^*$ \\
\end{tabular}
\end{ruledtabular}
\end{table*}

\begin{table*}[tb]
\caption{Calibration slope $a$ of the correlated matching gap versus cycle count $t$ on Willow records and on matched-model SI1000 simulations at $p=0.004$.}
\label{tab:supp_willow_calib}
\footnotesize\setlength{\tabcolsep}{4pt}
\begin{ruledtabular}
\begin{tabular}{lcccccc}
Data & $d$ & $t=10$ & $t=30$ & $t=70$ & $t=150$ & $t=250$ \\
\hline
Willow (RL prior) & 3 & $0.88$ & $0.74$ & $0.57$ & $0.31$ & $0.16$ \\
Willow (RL prior) & 5 & $0.86$ & $0.77$ & $0.68$ & $0.52$ & $0.38$ \\
Willow (RL prior) & 7 & $0.85$ & $0.79$ & $0.74$ & $0.64$ & $0.56$ \\
Simulation (SI1000 $p=0.004$, matched model) & 3 & $0.92$ & $0.83$ & $0.65$ & $0.38$ & $0.18$ \\
Simulation (SI1000 $p=0.004$, matched model) & 5 & $0.90$ & $0.85$ & $0.76$ & $0.60$ & $0.43$ \\
Simulation (SI1000 $p=0.004$, matched model) & 7 & $0.88$ & $0.87$ & $0.81$ & $0.72$ & $0.62$ \\
\end{tabular}
\end{ruledtabular}
\end{table*}

\begin{table*}[tb]
\caption{Effect of the decoding hierarchy and ensemble size on Willow records ($d=5,7, t\in\{10,30,50\}$). Failure counts are normalized by correlated MWPM on identical shots; mean times are measured on the central $Z$-basis region ($^*$our C++ Libra implementation).}
\label{tab:supp_willow_ablation}
\footnotesize\setlength{\tabcolsep}{4pt}
\begin{ruledtabular}
\begin{tabular}{cccccccccc}
$d$ & $t$ & \multicolumn{4}{c}{Failures relative to correlated MWPM} & \multicolumn{4}{c}{Mean time ($\mu\mathrm{s}$)} \\
 & & Cascade (ours) & $K=40$ & $K=61$, mixed $\sigma$ & Google Libra & Cascade (ours) & $K=40$ & $K=61$ & Libra$^*$ \\
\hline
5 & 10 & $0.861$ & $0.841$ & $0.838$ & $0.840$ & $356$ & $624$ & $983$ & $758$ \\
5 & 30 & $0.870$ & $0.858$ & $0.856$ & $0.852$ & $3941$ & $6457$ & $10589$ & $7262$ \\
5 & 50 & $0.873$ & $0.865$ & $0.862$ & $0.853$ & --- & --- & --- & --- \\
7 & 10 & $0.837$ & $0.802$ & $0.792$ & $0.788$ & $515$ & $918$ & $1509$ & $1124$ \\
7 & 30 & $0.797$ & $0.802$ & $0.791$ & $0.775$ & $4460$ & $9276$ & $14683$ & $9476$ \\
7 & 50 & $0.804$ & $0.822$ & $0.809$ & $0.785$ & --- & --- & --- & --- \\
\end{tabular}
\end{ruledtabular}
\end{table*}

\begin{table*}[tb]
\caption{Comparison of our Libra implementation, Google's published Libra predictions, and our three-stage cascade on Willow records, shown as logical failure counts relative to PyMatching correlated MWPM on identical shots.}
\label{tab:supp_willow_reimpl}
\footnotesize\setlength{\tabcolsep}{4pt}
\begin{ruledtabular}
\begin{tabular}{ccccccc}
$d$ & $t$ & Shots & Google corr. MWPM & Google Libra & Libra (our reimplementation) & Cascade (ours) \\
\hline
3 & 10 & 900000 & $0.944$ & $0.904$ & $0.917$ & $0.916$ \\
3 & 30 & 900000 & $0.952$ & $0.913$ & $0.925$ & $0.925$ \\
5 & 10 & 400000 & $0.954$ & $0.840$ & $0.862$ & $0.861$ \\
5 & 30 & 400000 & $0.960$ & $0.852$ & $0.872$ & $0.870$ \\
7 & 10 & 100000 & $0.986$ & $0.788$ & $0.816$ & $0.837$ \\
7 & 30 & 100000 & $0.974$ & $0.775$ & $0.796$ & $0.797$ \\
\end{tabular}
\end{ruledtabular}
\end{table*}

\emph{USTC Zuchongzhi 3.2.---}%
We analyze the public surface-code memory records from He \emph{et al.}~\cite{he2025zuchongzhi}, containing $9$ regions at $d=3$, $4$ at $d=5$, and the full $d=7$ code measured in the $X$ and $Z$ bases at $14$ cycle counts $t\in\{1,4,\dots,40\}$ with $50{,}000$ shots per configuration ($1.96\times10^7$ shots total), using the DEM compiled from \texttt{circuit\_fixed.stim}. Following Ref.~\cite{he2025zuchongzhi}, we fit the logical fidelity decay to extract $\varepsilon_d$ ($1\sigma$ bootstrap uncertainties) and fit $\varepsilon_d\propto\Lambda^{-(d+1)/2}$ over $d=3$--$7$ (Table~\ref{tab:supp_zcz}). On the same DEM, PyMatching correlated MWPM gives $\varepsilon_3=1.660(1)\%$, $\varepsilon_5=1.114(1)\%$, $\varepsilon_7=0.872(3)\%$, and $\Lambda=1.38(6)$. Evaluating the cascade on the correlation-calibrated DEM and odd-indexed evaluation split ($9.8\times10^6$ shots) of Zhang \emph{et al.}~\cite{zhang2026parallel} gives $\varepsilon_3=1.503(2)\%$, $\varepsilon_5=0.974(2)\%$, $\varepsilon_7=0.717(3)\%$, and $\Lambda=1.45(5)$ (versus $\varepsilon_7=0.845(3)\%$ for correlated MWPM).

\begin{table*}[tb]
\caption{Decoding results on Zuchongzhi 3.2 memory records: logical error per cycle $\varepsilon_d$ ($1\sigma$ bootstrap uncertainties) and suppression factor $\Lambda$ (fit standard error), compared with belief-matching values from He \emph{et al.}~\cite{he2025zuchongzhi}.}
\label{tab:supp_zcz}
\footnotesize\setlength{\tabcolsep}{4pt}
\begin{ruledtabular}
\begin{tabular}{lcccc}
Decoder & $\varepsilon_3$ (\%) & $\varepsilon_5$ (\%) & $\varepsilon_7$ (\%) & $\Lambda$ \\
\hline
Belief-matching, reported in Ref.~\cite{he2025zuchongzhi} & $1.532(2)$ & $1.012(2)$ & $0.783(3)$ & $1.40(6)$ \\
\textbf{Cascade (ours)} & $1.479(1)$ & $0.946(1)$ & $0.723(2)$ & $1.43(7)$ \\
\end{tabular}
\end{ruledtabular}
\end{table*}

\section{Cascade Decoding of the Triangular Color Code}
\label{sec:supp_s5}

\emph{A matching score for the two logical classes.---}%
We construct a confidence score by appending the logical observable to the DEM as an auxiliary detector and forcing its parity to $\ell=0$ or $\ell=1$. We test three solvers on the triangular 6.6.6 color code: BP-OSD-0 (\texttt{ldpc}, min-sum, $100$ iterations)~\cite{roffe2020}, Tesseract in its published default configuration~\cite{beni2025}, and the M\"obius restriction-lattice matcher Chromobius~\cite{gidney2023color,sahay2022mobius}. For Chromobius, the auxiliary detector has the color and basis of the boundary supporting the logical observable, so an observable-flipping boundary fault produces a valid three-color detector triplet.

\begin{figure*}[tb]
\includegraphics[width=\textwidth]{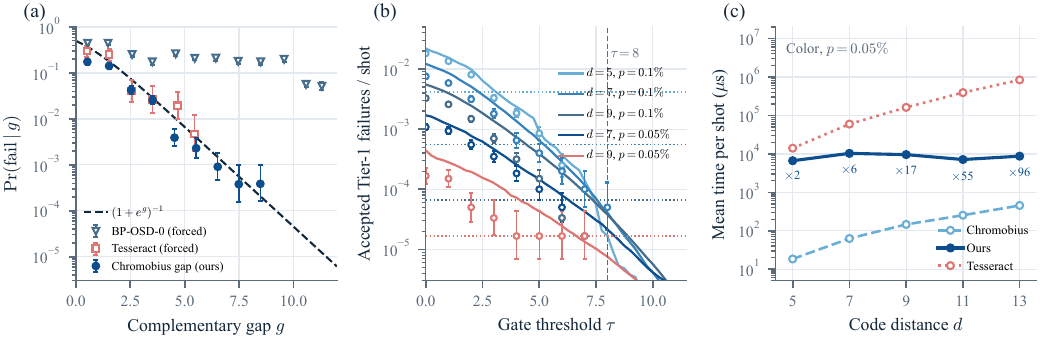}
\caption{Color-code calibration and benchmarks. (a)~Conditional failure probability versus score $g$ for forced BP-OSD-0 and forced Tesseract (on Stim's $d=5, r=5, p=0.002$ color-code circuit) and our normalized Chromobius margin (on the $d=7, r=28, p=0.001$ superdense circuit), compared with $(1+e^g)^{-1}$. (b)~Estimated first-stage residual error $N^{-1}\sum_{g_i\geq\tau}(1+e^{g_i})^{-1}$ (solid curves) and observed first-stage failures per record (open circles, $68\%$ Jeffreys intervals) versus threshold $\tau$; horizontal dotted lines show Tesseract's error rate. (c)~Mean runtime across $d=5$--$13$ at $p=0.05\%$ ($r=4d$ rounds~\cite{gidney2023color}); labels give speedups over identical standalone degree-3 error-sparsified Tesseract, whose $d=11,13$ times come from random subsamples. The corresponding $p=0.1\%$ runtimes are in Fig.~\ref{fig:bench}(f).}
\label{fig:supp_color}
\end{figure*}

Because Chromobius embeds elementary $1$-, $2$-, and $3$-detector circuit faults redundantly across its restricted M\"obius matching subgraphs (median matching-to-fault weight ratios are $1.9$ for single-detector faults and $1.7$ for two-detector faults), we retain the prediction $\hat\ell$ from unmodified Chromobius and apply an approximate factor-$1/2$ normalization to its forced cost difference:
\begin{equation}
g=\frac{w_{1\oplus\hat\ell}-w_{\hat\ell}}{2}.
\end{equation}
Records with $g<0$ (where unmodified Chromobius disagrees with the lighter forced solve) are always deferred. Figure~\ref{fig:supp_color}(a) compares these scores: on Stim's $d=5, r=5, p=0.002$ color-code memory circuit, the forced BP-OSD-0 gap remains overconfident ($\Pr(\mathrm{fail}\mid g)\approx 0.2$ over $g=4$--$10$) whereas the forced Tesseract gap tracks $(1+e^g)^{-1}$ (at $\sim 1\,\mathrm{s}$ per record); alongside them, our Chromobius margin on the $d=7, r=28, p=0.001$ superdense circuit tracks $(1+e^g)^{-1}$ over four decades of failure probability ($0.15$--$1.3\,\mathrm{ms}$ per record for Chromobius across $d=5$--$9$). BP-OSD-0 serves here as a negative control: its loopy-BP marginals are not an energy gap, and the OSD-0 truncation leaves correlated faults uncorrected, so forcing the observable parity does not produce a calibrated two-class score.

On the actual superdense $r=4d$ color-code circuits benchmarked below, fitting Eq.~\eqref{eq:supp_logistic} over $g\geq 0$ directly confirms that the factor-$1/2$ normalization restores safe calibration without overconfidence: at $p=10^{-3}$, the global slope rises from raw unnormalized values $a_{\mathrm{raw}}=0.53$--$0.60$ to mildly conservative normalized slopes $a=1.07\ [1.03,1.12]$ ($d=5$, $g<0$ fraction $2.29\%$), $1.16\ [1.09,1.23]$ ($d=7$, $1.08\%$), $1.18\ [1.13,1.25]$ ($d=9$, $0.41\%$), $1.21\ [1.14,1.28]$ ($d=11$, $0.17\%$), and $1.20\ [1.09,1.33]$ ($d=13$, $0.07\%$); at $p=5\times 10^{-4}$, the normalized slopes are $a=1.09\ [1.04,1.15]$ ($d=5$, $g<0$: $0.56\%$), $1.10\ [1.02,1.19]$ ($d=7$, $0.14\%$), and $1.31\ [1.09,1.63]$ ($d=9$, $0.04\%$; $95\%$ profile-likelihood intervals).

\emph{Superdense circuits, threshold selection, and accuracy.---}%
We benchmark the superdense memory-$Z$ circuits of Ref.~\cite{gidney2023color} (Zenodo record 10375289, $r=4d$ rounds, uniform circuit noise $p$), sending records with $g<\tau$ to degree-3 error-sparsified Tesseract (beam width $20$, $21$ detector orderings, priority-queue limit $10^6$, beam climbing; $99.995\%$ agreement with default Tesseract at one-fifth the cost). All standalone Tesseract benchmarks and reported speedups use this \emph{identical} degree-3 error-sparsified configuration, so runtime speedups reflect purely the calibrated gating gain rather than error sparsification. Figure~\ref{fig:supp_color}(b) compares the estimate $\widehat{E}_\res(\tau)=N^{-1}\sum_{g_i\geq\tau}(1+e^{g_i})^{-1}$ with observed first-stage failures, motivating $\tau=8$ for all color-code benchmarks.

Table~\ref{tab:supp_color} and Figs.~\ref{fig:bench}(d)--(f) and~\ref{fig:supp_color}(c) summarize the results. The fitted threshold rises from Chromobius's $0.313^{+0.016}_{-0.013}\%$ to $0.457^{+0.020}_{-0.019}\%$, matching standalone Tesseract ($0.457^{+0.020}_{-0.017}\%$) and reducing $P_L$ by factors of $8$--$100$ across $d=5$--$9$ at $p\leq 0.3\%$. Below threshold, the deferred fraction falls from $35.1\%$ ($d=5$) to $0.13\%$ ($d=13$) at $p=0.05\%$, yielding $55\times$ ($d=11$) and $96\times$ ($d=13$) speedups over standalone Tesseract with zero observed failures in $6\times 10^4$ shots ($95\%$ upper bound $5.0\times 10^{-5}$) and gap-estimated residual risk down to $4.4\times 10^{-7}$ at $d=13$ [Fig.~\ref{fig:supp_color}(c)]. At $p=0.1\%$, deferral falls to $5.8\%$ ($d=13$) and $2.3\%$ ($d=15$), giving $10.3\times$ and $20.5\times$ speedups with zero observed logical failures in $2\times10^4$ records at $d=11$--$15$ ($95\%$ upper bound $1.5\times 10^{-4}$) and gap-estimated residual risk of $1.4\times10^{-5}$ ($d=13$) and $6.1\times10^{-6}$ ($d=15$) [Fig.~\ref{fig:bench}(f)]; because finite-size scaling suggests that fixed $\tau=8$ approaches its crossover near $d\gtrsim 9$--$11$ at $p=0.1\%$, keeping committed residual risk below Tesseract's extrapolated error rate at larger distances may require increasing the threshold with $d$ (governed asymptotically by the full rate function in Sec.~\ref{sec:supp_s1}).

\begin{table*}[tb]
\caption{Cascade decoding of the triangular 6.6.6 color code using the superdense memory-$Z$ circuits of Ref.~\cite{gidney2023color} ($r=4d$ rounds, uniform noise $p$). Logical error rates $P_L$ are shown for published and reproduced Chromobius results, identical standalone degree-3 error-sparsified Tesseract, and the cascade ($\tau=8$; failure counts in parentheses; zero-failure rows list $95\%$ upper bounds $3/N$), alongside the deferred fraction, predicted residual error, and mean runtime in milliseconds (standalone Tesseract time in parentheses; $d\geq 11$ Tesseract times from random subsamples of $281$--$1063$ shots).}
\label{tab:supp_color}
\footnotesize\setlength{\tabcolsep}{3.5pt}
\begin{ruledtabular}
\begin{tabular}{cccccccccc}
 & & & \multicolumn{2}{c}{Chromobius} & & \multicolumn{4}{c}{Cascade, $\tau=8$} \\
$d$ & $r$ & $p$ & Ref.~\cite{gidney2023color} & this work & Tesseract & $P_L$ & escalated & pred. residual & ms/shot (Tess.) \\
\hline
5 & 20 & $10^{-3}$ & $2.9\times 10^{-2}$ & $3.1\times 10^{-2}$ (627) & $4.2\times 10^{-3}$ (83) & $4.2\times 10^{-3}$ (83) & $82.9\%$ & $1.7\times 10^{-5}$ & $29$ ($31$) \\
7 & 28 & $10^{-3}$ & $1.2\times 10^{-2}$ & $1.1\times 10^{-2}$ (226) & $5.5\times 10^{-4}$ (11) & $6.0\times 10^{-4}$ (12) & $50.9\%$ & $4.1\times 10^{-5}$ & $110$ ($155$) \\
9 & 36 & $10^{-3}$ & $4.7\times 10^{-3}$ & $4.6\times 10^{-3}$ (279) & $6.7\times 10^{-5}$ (4) & $6.7\times 10^{-5}$ (4) & $28.8\%$ & $3.8\times 10^{-5}$ & $208$ ($478$) \\
11 & 44 & $10^{-3}$ & $1.8\times 10^{-3}$ & $1.8\times 10^{-3}$ (218) & --- & $<1.5\times 10^{-4}$ (0) & $14.1\%$ & $2.6\times 10^{-5}$ & $305$ ($1403$) \\
13 & 52 & $10^{-3}$ & $6.3\times 10^{-4}$ & $6.2\times 10^{-4}$ (74) & --- & $<1.5\times 10^{-4}$ (0) & $5.8\%$ & $1.4\times 10^{-5}$ & $329$ ($3387$) \\
15 & 60 & $10^{-3}$ & $2.2\times 10^{-4}$ & $2.5\times 10^{-4}$ (5) & --- & $<1.5\times 10^{-4}$ (0) & $2.3\%$ & $6.1\times 10^{-6}$ & $372$ ($7608$) \\
5 & 20 & $5\times 10^{-4}$ & $7.4\times 10^{-3}$ & $6.6\times 10^{-3}$ (265) & $2.8\times 10^{-4}$ (11) & $2.8\times 10^{-4}$ (11) & $35.1\%$ & $5.9\times 10^{-5}$ & $7$ ($14$) \\
7 & 28 & $5\times 10^{-4}$ & $1.6\times 10^{-3}$ & $1.7\times 10^{-3}$ (100) & $1.7\times 10^{-5}$ (1) & $1.7\times 10^{-5}$ (1) & $10.5\%$ & $2.2\times 10^{-5}$ & $10$ ($60$) \\
9 & 36 & $5\times 10^{-4}$ & $3.6\times 10^{-4}$ & $3.3\times 10^{-4}$ (20) & $1.7\times 10^{-5}$ (1) & $1.7\times 10^{-5}$ (1) & $2.9\%$ & $7.6\times 10^{-6}$ & $10$ ($162$) \\
11 & 44 & $5\times 10^{-4}$ & $7.7\times 10^{-5}$ & $5.8\times 10^{-5}$ (15) & --- & $<5.0\times 10^{-5}$ (0) & $0.60\%$ & $2.0\times 10^{-6}$ & $7.1$ ($392$) \\
13 & 52 & $5\times 10^{-4}$ & $1.5\times 10^{-5}$ & $1.9\times 10^{-5}$ (5) & --- & $<5.0\times 10^{-5}$ (0) & $0.13\%$ & $4.4\times 10^{-7}$ & $8.7$ ($841$) \\
\end{tabular}
\end{ruledtabular}
\end{table*}

\bibliography{references}